\documentclass[final]{agujournal2019}
\usepackage{url} %this package should fix any errors with URLs in refs.
\usepackage{lineno}

\usepackage{mathtools}
\usepackage{caption}
\usepackage{subcaption}
\usepackage{placeins}
\usepackage{amsmath}
\usepackage{amsfonts}
\usepackage{amsthm}
\usepackage{amsbsy}
\usepackage{algorithm}
\usepackage{algpseudocode}
\usepackage{natbib}
\usepackage{tikz}
\usepackage{multirow}
\usetikzlibrary{arrows.meta, positioning}
\usepackage{comment}

\usepackage{makecell}
\usepackage{array,booktabs,tabularx}
\usepackage{amssymb}

\usepackage[textsize=tiny]{todonotes}
\definecolor{darkgreen}{rgb}{.15,.55,0}

\draftfalse
\usepackage{ragged2e}

\AtBeginDocument{%
  \setlength{\JustifyingParindent}{\parindent}%
  \justifying
}
\journalname{}
\begin{document}
\nolinenumbers
\renewcommand{\makeLineNumber}{}

\title{Learning to Predict Subsurface Quantities of Interest from Their Own Histories}
\authors{Xuqi Zhang\affil{1}, Hannah Lu\affil{1,2}}

\affiliation{1}{The Department of Aerospace Engineering and Engineering Mechanics, The University of Texas at Austin, Austin, TX, USA}

\affiliation{2}{The Oden Institute for Computational Engineering and Sciences, The University of Texas at Austin, Austin, TX, USA}

\correspondingauthor{Hannah Lu}{hannah.lu@austin.utexas.edu}

\begin{keypoints}
\item Data-driven models predict subsurface quantities of interest from their own histories without other state or geological property inputs.
\item Mori-Zwanzig theory motivates memory-based learning to account for unresolved states and uncertain geological properties.
\item Low-dimensional surrogates enable rapid prediction in complex multiphysics subsurface systems with high-dimensional full states.
\end{keypoints}

\begin{abstract}
Many subsurface applications require predictions of only a few quantities of interest (QoIs), although the underlying systems involve high-dimensional states, coupled physical processes, and uncertain geological properties. Direct prediction of these QoIs is challenging because their evolution depends on information that is not contained in their instantaneous values. In this work, we learn to forecast QoIs from their own histories using a data-driven approach that requires no other state or geological property inputs to the surrogate. We treat geological properties and unobserved physical states as unresolved variables. Motivated by the Mori-Zwanzig formalism, we use memory-based flow map learning (FML) to approximate their influence through finite QoI histories. Prescribed operational controls are included when applicable. We evaluate the approach using numerical examples of well production rates, carbon dioxide plume-center migration, and maximum fault slip tendency, spanning flow, transport, and coupled geomechanics in reservoir simulation. Tests on geological realizations excluded from training show that the learned models capture the principal temporal behavior of the target QoI responses. Once an initial history is supplied, the surrogates provide forecasts at substantially lower online cost than full-order simulations. These results demonstrate that low-dimensional QoI response histories can support efficient forecasting in complex multiphysics subsurface systems without reconstructing the full state or identifying the uncertain geological properties.
\end{abstract}

\section*{Plain Language Summary}
Predicting underground behavior is important for energy resources management and operation, but detailed simulations are costly and geological properties are often uncertain. We use machine learning to predict selected outcomes directly from their past behavior, without supplying other underground measurements or geological properties to the model. Tests using simulated data show that the approach captures key changes under unknown geological conditions. This offers a way to make fast predictions for complex underground systems while focusing on the outcomes needed for practical decisions.

\section{Introduction}
Physics-based simulation of subsurface flow and transport supports groundwater management, hydrocarbon and geothermal energy production, geological carbon storage, and subsurface energy storage. These applications involve nonlinear, coupled processes in heterogeneous, and inherently uncertain porous media~\citep{finsterle2014advances,lie2019introduction}. Their numerical resolution often requires fine spatial grids, small time steps, and repeated nonlinear solves, resulting in high-dimensional and computationally expensive models~\citep{pau2012adaptive, rasmussen2021open,white2019two, jenny2009unconditionally,miller2013numerical}. This cost becomes particularly restrictive in many-query tasks, including uncertainty quantification, history matching, data assimilation, and operational optimization, where simulations must be repeated across geological realizations and/or operating conditions~\citep{cremon2018monte,aanonsen2009ensemble,oliver2011recent,emerick2013ensemble,van2009robust}. Real-time monitoring, closed-loop reservoir control, and digital twins further require repeated model updating and optimization as new observations become available, imposing further demands on prediction speed~\citep{jansen2008model,capolei2013waterflooding,li2015compressed,keilegavlen2024porotwin}.

On the other hand, operational decisions often depend on a small set of quantities of interest (QoIs), such as well production rates, bottomhole pressures, cumulative fluid volumes, plume migration metrics, and indicators of fault instability~\citep{jansen2008model,chadwick2015underground,streit2004estimating}. These quantities are much \emph{lower dimensional} than the spatially distributed pressure, saturation, and displacement fields evolved by the full physical model. In a conventional simulation workflow, their predictions are obtained by postprocessing the full-state solution. Their low dimension, however, does not guarantee closed evolution equations in terms of their instantaneous values alone~\citep{chorin2002optimal,gilani2021kernel}. Different physical states or geological realizations can produce the same instantaneous QoI values but different future responses, even under the same prescribed controls. A governing model expressed only in terms of the current QoIs and known controls is therefore generally unavailable. Predicting a few decision-relevant quantities can therefore still require evolving a high-dimensional system, motivating methods that reduce the computational cost of the underlying simulations.

To reduce the computational costs, reduced-order models and data-driven surrogate models provide efficient approximations of the underlying simulations. Projection-based methods approximate the full state in low-dimensional  subspaces and derive reduced governing equations by projection~\citep{benner2015survey}, with applications to reservoir simulation, control and history matching~\citep{vermeulen2005inverse,cardoso2009development,jansen2017use,jin2018reduced,jiang2019implementation,he2013reduced}. Deep neural network-based surrogate models predict spatially distributed flow responses across permeability realizations~\citep{zhu2018bayesian,mo2019deep,tartakovsky2020physics,he2020physics,wang2021deep} and learn latent state dynamics under time-varying well controls~\citep{jin2020deep}. Operator-learning methods approximate mappings between input and solution fields~\citep{lu2021deeponet,kovachki2023neural}, with applications to multiphase subsurface flow~\citep{wen2022ufno}. Although these approaches can predict full fields or selected outputs efficiently, their construction or use may require state data, access to governing operators, or explicit geological inputs. 

A complementary approach is to learn the evolution of the QoIs directly, without constructing a reduced or surrogate model of the underlying full-state dynamics. Flow map learning (FML) provides a data-driven framework for this purpose~\citep{churchill2023flow}. FML learns discrete-time evolution maps directly from trajectory data, allowing the system state to be advanced over a prescribed time interval without explicitly identifying the continuous-time governing equations~\citep{qin2019data}. Extensions incorporate parameter dependence to support uncertainty quantification~\citep{qin2021deep}. For partially
observed systems, the Mori-Zwanzig formalism shows that eliminating unresolved variables generally introduces memory and a forcing term associated with unresolved initial conditions into the observed dynamics~\citep{mori1965transport,zwanzig1973nonlinear}. Motivated by this representation, memory-based FML learns an approximate evolution map from a finite history of the observed variables~\citep{fu2020learning}. This approach has been extended to systems with hidden time-independent parameters, whose values are not supplied during training or prediction~\citep{fu2022hidden}, and to targeted digital twins that evolve selected QoIs without reconstructing the full
state~\citep{chen2025targeted}. In subsurface applications, our previous work
developed QoI-oriented FML surrogates for coupled thermal-hydrological-chemical
processes~\citep{lu2021data} and for quantities associated with fluid leakage and fault instability~\citep{lu2025uncertainty}. Both studies retained the relevant
physical parameters as explicit surrogate inputs.

In many subsurface settings, however, geological properties are not directly known, and conventional physics-based forecasting typically relies on history matching or parameter estimation to constrain them before predicting the QoIs. Here, we develop and evaluate memory-based surrogates that forecast subsurface QoIs from their own histories, without additional physical-state or geological-property inputs during training or prediction. Known operational controls are supplied when applicable. We investigate whether finite response histories provide sufficient information about the effects of unresolved states and geological variability to support forecasting without explicitly identifying the underlying properties. Numerical studies span heterogeneous flow, two-phase plume migration, and coupled flow-geomechanical response, focusing on low-dimensional outputs of systems with high-dimensional states and coupled physical processes. We evaluate recursive prediction accuracy on geological realizations excluded from training and compare online prediction costs with those of the corresponding full-order simulations once an initial QoI history is supplied. By reducing the need for geological parameter estimation and full-state simulation during forecasting, this approach can serve as a critical enabler of subsurface digital twins and closed-loop reservoir control by supporting rapid updates to decision-relevant predictions.

The remainder of this paper is organized as follows. Section~\ref{sec:problem} formulates the prediction problem and introduces the physical systems, uncertain properties, and target QoIs. Section~\ref{sec:method} presents the learning approach and evaluation protocol. Section~\ref{sec:results} reports the predictive results and computational costs and discusses their implications and limitations. Section~\ref{sec:conclusions} concludes the paper.

\section{Subsurface QoI prediction problems under geological uncertainty}\label{sec:problem}
We consider three classes of subsurface problems of increasing physical complexity: single-phase flow in heterogeneous reservoirs under constant-rate injection (CI1P) and time-varying injection control (PI1P), two-phase CO$_2$ plume migration (CI2P), and coupled flow-geomechanical fault response (CR2D). Geological properties vary across realizations in all four cases. We first introduce a general mathematical formulation and then describe the physical configurations, operating conditions, and geological uncertainties associated with each problem.

\subsection{General formulation}\label{sec:setup}
We consider a multi-physics system  governed by a system of coupled partial differential equations (PDEs):
\begin{equation}
 \partial_t s_i
  = \mathcal{F}_i(\mathbf{s};p), 
  \quad \mathbf x,t \in \mathcal{D} \times [0,T], 
  \quad i = 1, \ldots, N_\text{sv}, 
  \label{eq:pde}
\end{equation}
where the $N_\text{sv}$ state variables $\mathbf{s}(\mathbf{x},t) = (s_1, \ldots, s_{N_\text{sv}})$ vary in space $\mathbf{x} \in \mathcal{D}$ and time $t \in [0,T]$ throughout the domain $\mathcal{D}$ during the time interval $[0,T]$. $p$ denotes the system parameters and $\mathcal{F}_i$ are (linear/nonlinear) differential operators that contain spatial derivatives. The parameter set $p$ broadly encompasses (a) physical parameters characterizing geometry, material properties, and boundary and initial conditions; (b) parameters in constitutive relations, such as those in the Corey model for relative permeabilities in multiphase flow; and (c) control variables,  including operational inputs such as well rates or bottomhole pressure (BHP). For convenience, we consider $p = [p_c(t),p_u]^\top$ where $p_c(t)$ denotes the time dependent control inputs and $p_u$ denotes the time independent parameters. 

Since the operators $\mathcal{F}_i$ are generally nonlinear and coupled across multiple interacting physical processes and scales, analytic solutions are intractable, and the system~\eqref{eq:pde} is typically solved numerically on discretized spatial and temporal domains:
\begin{equation}\label{eq:fm}
    S^{n+1} = F(S^n, c^n; u), \quad S^n\in \Omega_S\subset \mathbb R^{N_S}, \quad c^n\in \Omega_c\subset \mathbb R^{N_c},\quad u\in\Omega_u\subset  \mathbb R^{N_u},
\end{equation}
where $S^n$ represents the numerical discretization of the state variables $\mathbf s(\mathbf x, t)$ over the spatial domain at time $t^n$, $c^n$ represents the time-dependent control parameters, and $u$ collects the time-independent physical parameters of the numerical model. It represents the parameters \(p_u\), including the discretized values or coefficients of any spatially varying geological fields. Without loss of generality, we consider a uniform time discretization with constant time step $\Delta t > 0$, such that $t^n = n \Delta t$ for $n = 0, 1, \ldots, N_T$. Depending on the spatial resolution, the dimension of $S$, denoted by $N_S$, is often very large ($N_S\gg 1$), and the discrete evolution operator $F$ is typically highly nonlinear. In practical reservoir simulations, $N_S$ can easily reach millions of degrees of freedom, and the mapping $F$ lacks an explicit functional form due to implicit time integration (e.g., Newton iterations) and/or the use of gray-box commercial simulators (e.g., CMG~\citep{cmg2022gem}).

In large-scale subsurface operations, the full field state \( \mathbf s \) is rarely observable in practice.  
Measurements are typically sparse in space and limited to a few accessible locations, such as wells or monitoring points.  
Moreover, in many cases, the quantities of engineering relevance are not the full state variables but rather a subset or a low dimensional functional of the full states that captures key system behavior, informs operational performance, or quantifies environmental risks.  This is especially true for multi-scale systems, where only variables of one particular scale are measured and/or of interest. 
These QoIs, denoted by \( \mathbf q \), may represent, for example, well production rates, cumulative CO$_2$ retained in the storage reservoir, leakage flux along regional faults, pressure changes in caprock integrity, or geomechanical indicators of fault instability.  We define the QoIs through a mapping \( \mathcal{M} \) from the full state to a lower-dimensional QoI space:
\begin{equation}
  \mathbf q  = \mathcal{M}(\mathbf s), 
  \quad \mathbf q\in \Omega_q\subset \mathbb R^{N_q},
  \label{eq:qoi}
\end{equation}
where $N_q$ is often as low as $O(1)$. The map $\mathcal{M}$ can represent, e.g., observation at specified location or accumulation within a subdomain $\mathcal D_i \subset \mathcal D$. Correspondingly, we can define the discrete approximation of the QoIs as
\begin{equation}\label{eq:qoi-dis}
    Q^{n} = M(S^n),\quad Q^n\in\Omega_Q\subset  \mathbb R^{N_Q}.
\end{equation}
The dimensions of the QoIs $N_Q$ are significantly smaller than those of the full systems $N_S$ (i.e., $N_Q\ll N_S$). 

A closed evolution equation involving only the QoIs and known controls is generally unavailable, because future QoIs also depend on unresolved state variables and geological properties. In a conventional simulation workflow, the QoIs are obtained by  first solving the system~\eqref{eq:pde}, via its discrete model~\eqref{eq:fm}, and then computing the QoIs through~\eqref{eq:qoi-dis}. The dynamics of the QoIs thus follow
\begin{equation}\label{eq:qoi-true}
    Q^{n+1} = M(S^{n+1}) = M\circ F(S^n,c^n;u).
\end{equation}
The projected state $Q^n=M(S^n)$ generally does not determine the full state $S^n$ or the hidden parameters $u$. Thus, this identity alone does not provide a closed update in terms of $Q^n$ and the known controls.

The objective of this paper is to assess direct subsurface QoI prediction using data-driven methods, with the full system state and time-independent geological fields withheld from the surrogate inputs. For each case, we train a reduced model of the form
\begin{equation}\label{eq:goal}
Q^{n+1} \approx G(Q^n, \ldots),
\end{equation}
where $G$ is a learned mapping that may incorporate additional inputs but, crucially, does not take $S^n$ and $u$ as explicit inputs. Such a model enables efficient prediction of QoIs directly relevant to field-scale decision-making. This formulation, formally defined as \emph{targeted digital twin} (tDT) in~\citep{chen2025targeted}, fits naturally within the \emph{physical-to-digital-to-physical} (PDDP) framework~\citep{xiu2025computational}, providing a scalable foundation for developing subsurface digital twins.

\subsection{Single-phase well production}\label{sec:setup-1P}
\begin{figure}[!htbp]
  \centering
  \includegraphics[width=\textwidth]{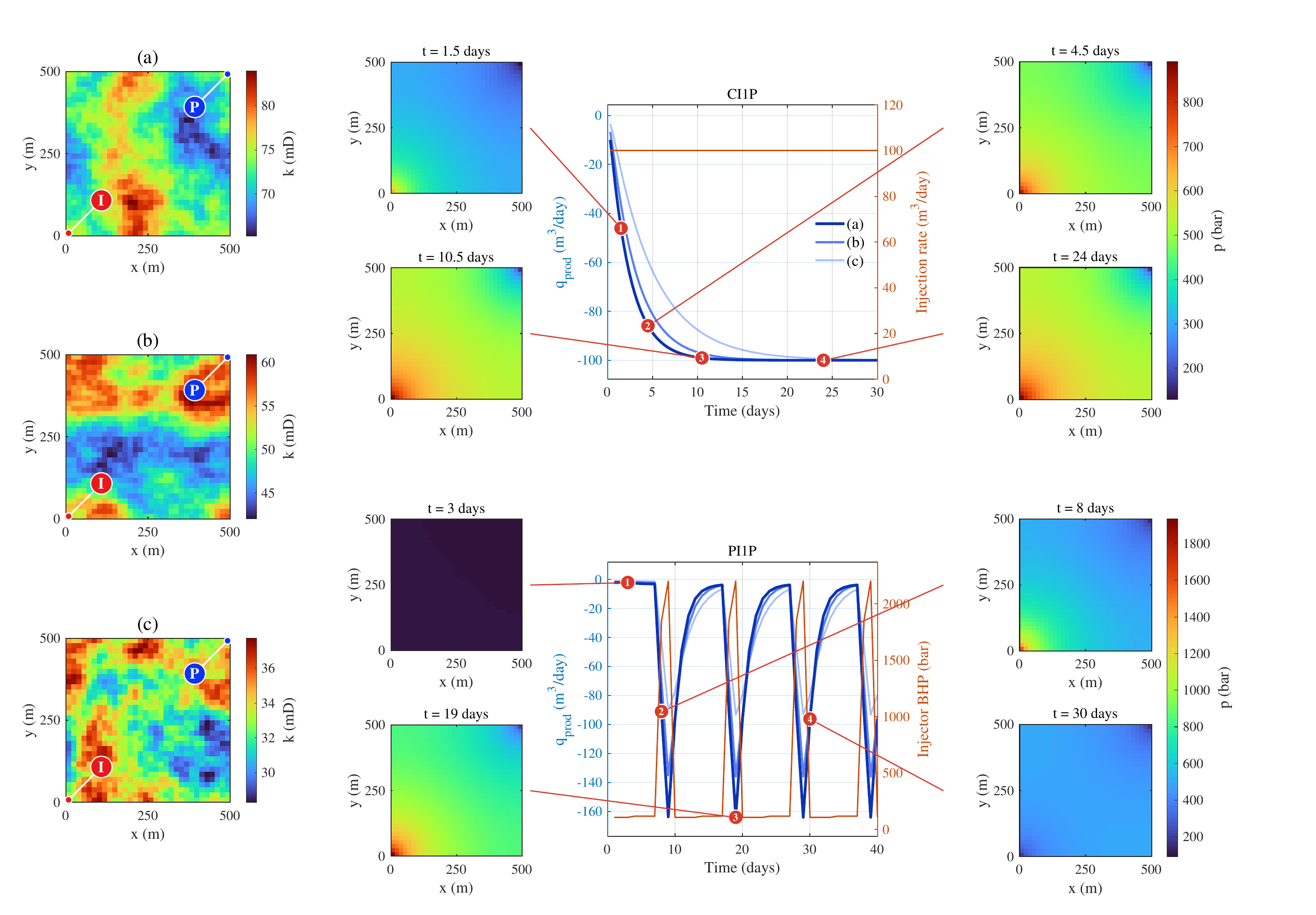}
\caption{Single-phase flow in a heterogeneous quarter five-spot reservoir. Left: three representative permeability realizations (a)--(c), with the injector (I) and producer (P) locations indicated. Right: producer water-rate responses under constant-rate injection (CI1P, top) and time-varying injection control (PI1P, bottom), together with pressure-field snapshots at selected times. Red markers and connecting lines associate the snapshots with the corresponding point on the production-rate trajectories.}
  \label{fig:1P}
\end{figure}

%% the relevance and importance of the probelm
The quarter five-spot configuration is a classical benchmark in reservoir simulation, consisting of an injection well and a production well near diagonally opposite corners of a square domain~\citep{lie2019introduction}. Its simple geometry provides a useful starting point for examining how permeability heterogeneity and well operation influence reservoir responses. We consider single-phase water flow in a horizontal, square reservoir of size $500$m $\times$ $500$m, with an injection well and a production well located at diagonally opposite corners (see Figure~\ref{fig:1P}). The reservoir is initially fully saturated with water at a uniform pressure of $100$ bar, and all external boundaries are impermeable. The flow is governed by mass conservation and Darcy's law:
%% equation details
\begin{equation}\label{eq:1p}
\begin{aligned}
    &\frac{\partial(\phi\rho_w)}{\partial t}
    + \nabla\cdot(\rho_w\boldsymbol v_w)
    = r_w,\\
    &\boldsymbol v_w
    = -\frac{\mathbf k}{\mu_w}
       \left(\nabla P_w-\rho_w\boldsymbol g\right).
\end{aligned}
\end{equation}
Here, the water pressure $s=P_w$ is the state variable, and $p_u=\mathbf k(\mathbf x)$ denotes the uncertain, spatially heterogeneous permeability field. The water density $\rho_w$ depends on pressure, while the water viscosity $\mu_w$, and the reservoir porosity $\phi$ are constant. The gravity term $\mathbf g$ vanishes for the horizontal domain and  source term $r_w$ accounts for well injection and production. The physical  parameters are summarized in Table~\ref{tab:params-1p}.

We consider two operating scenarios, both with the production well maintained at a constant bottomhole pressure of 90 bar.
\begin{itemize}
    \item \textbf{Constant-rate injection (CI1P)}:   Water is injected at a constant rate of $q_{\mathrm{inj}}=100\,\mathrm{m^3/day}$ for 30 days.

    \item \textbf{Time-varying injection control (PI1P)}: The injector alternates between pressure and rate control over a ten-day cycle, repeated for a total of 500 days. The detailed operating schedule is provided in Table~\ref{tab:params-1p}. During pressure-controlled periods, the injection rate is determined by the prescribed bottomhole pressure and the evolving reservoir pressure. Consequently, although the operating schedule is identical across permeability realizations, the resulting injection-rate histories \(p_c(t)\) differ.
\end{itemize}

Geological uncertainty $p_u$ is represented through an ensemble of spatially correlated permeability fields $\mathbf k(\mathbf x)$ with varying correlation lengths. The generation procedure and statistical characteristics of the ensemble are summarized in Table~\ref{tab:perm-ensemble}.

In both operating scenarios, the QoI is the scalar producer water rate at surface conditions \(Q^n = q_\text{prod}^n\), with negative values indicating production. This depends on the evolving reservoir pressure field $S^n$, which varies across different permeability fields. As illustrated in Figure~\ref{fig:1P}, different permeability realizations give rise to distinct transient production responses under the same prescribed operating schedule. For each operating scenario, we seek to learn a model of the form~\eqref{eq:goal} that predicts the producer water rate without requiring the underlying permeability field or the reservoir pressure field as inputs.

\subsection{Two-phase CO$_2$ plume migration}\label{sec:setup-2P}

In geological carbon storage, CO$_2$ injected into a saline formation is typically less dense than the resident brine and migrates upward and outward from the injection well, along pathways controlled by permeability heterogeneity. The position of the resulting plume is a primary monitoring target for assessing storage conformance and containment~\citep{chadwick2015underground}.

\begin{figure}[!htbp]
  \centering
  \includegraphics[width=\textwidth]{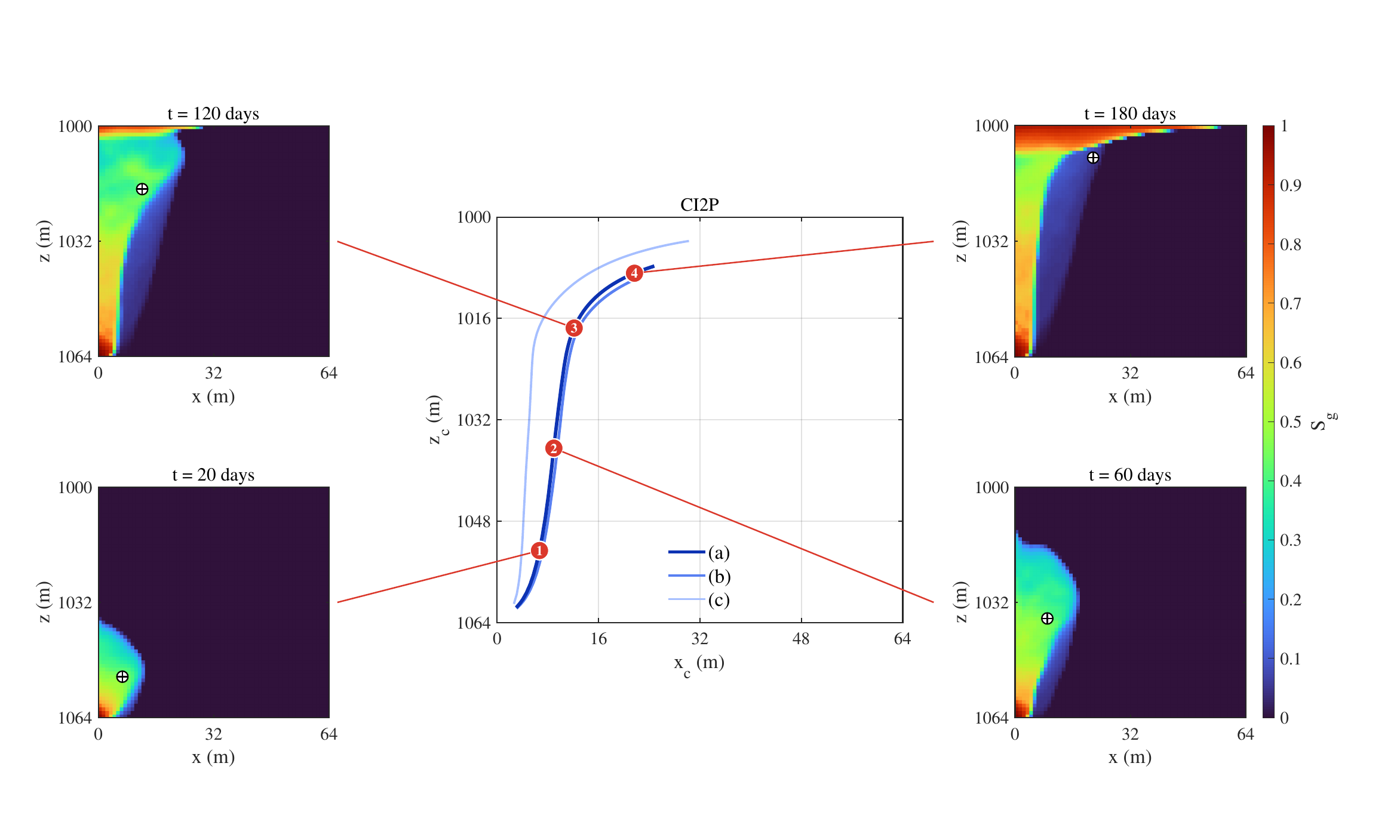}
\caption{Two-phase CO$_2$ plume migration under constant-rate injection (CI2P). Center: plume-center trajectories in the $x$--$z$ plane for three representative permeability realizations (a)-(c). Left and right: CO$_2$ saturation snapshots for permeability realization (a) at selected times, with the plume center marked by $\oplus$. Red markers and connecting lines associate the snapshots with the corresponding points on the plume-center trajectory.}
  \label{fig:2P}
\end{figure}

The formation is modeled as an axisymmetric cross-section \(\mathcal D=[0\)m, \(64\)m\(]\times[1000\)m, \(1064\)m\(]\), where \(x\) denotes the radial distance from the vertical injection axis and \(z\) denotes depth (see Figure~\ref{fig:2P}). The formation is initially at hydrostatic pressure and saturated with brine containing no dissolved CO$_2$. The outer boundary \(x=64\,\mathrm{m}\) is held at the initial hydrostatic pressure and allows fluid to leave the domain, whereas the top and bottom boundaries are impermeable.

We model CO$_2$ injection into the formation as two-phase, two-component flow in black-oil form. %in which brine constitutes the liquid phase and CO$_2$ forms a gas phase that can dissolve in the brine:
Under the reservoir conditions considered here, free-phase CO$_2$ is supercritical, and a portion of the injected CO$_2$ dissolves in the brine. The flow is governed by component mass conservation and Darcy's law:

\begin{equation}\label{eq:2p}
\begin{aligned}
    &\frac{\partial}{\partial t}\left(\phi\,b_bS_b\right)
    + \nabla\cdot\left(b_b\boldsymbol v_b\right)
    = 0,\\
    &\frac{\partial}{\partial t}\left[\phi\left(b_gS_g+R_sb_bS_b\right)\right]
    + \nabla\cdot\left(b_g\boldsymbol v_g+R_sb_b\boldsymbol v_b\right)
    = r_g,\\
    &\boldsymbol v_\alpha
    = -\frac{k_{r\alpha}}{\mu_\alpha}\mathbf k
       \left(\nabla P-\rho_\alpha\boldsymbol g\right),
    \qquad \alpha\in\{b,g\}.
\end{aligned}
\end{equation}
The first two equations express conservation of the brine and CO$_2$ components, written in terms of volumes at surface conditions. The subscripts $b$ and $g$ denote the brine and free CO$_2$ phases, with saturations satisfying $S_b+S_g=1$, densities $\rho_\alpha$, viscosities $\mu_\alpha$, and relative permeabilities $k_{r\alpha}(S_g)$. The inverse formation-volume factors $b_\alpha(P)$ relate phase volumes at reservoir and surface conditions, and $R_s$ is the volume of CO$_2$ dissolved in a unit volume of brine, both measured at surface conditions. In this model, free-phase CO$_2$ is present only where the brine is saturated with dissolved CO$_2$. Capillary pressure is neglected in this case, so that both phases share the pressure $P$. The state variables are $\mathbf s=(P,S_g)$, and $p_u=\mathbf k(\mathbf x)$ again denotes the uncertain, spatially heterogeneous permeability field (see Table~\ref{tab:perm-ensemble}). The physical parameters are summarized in Table~\ref{tab:params-2p}. The source $r_g$ denotes the surface volume of CO$_2$ per unit bulk volume and time. In this scenario \textbf{(CI2P)}, CO$_2$ is injected at the base of the formation on the axis at a constant mass rate of 10 metric tons per day ($10^4\,\mathrm{kg/day}$) for 200 days.

 The QoI is the center of the free-phase CO$_2$ plume, $Q^n=M(S^n)=(x_c(t^n),z_c(t^n))^\top$, which summarizes its upward migration and radial spreading. At time $t$, the cells contributing to the plume are selected using the saturation threshold
\begin{equation}
    \mathcal{P}(t)
    =
    \left\{
        i \,\middle|\,
        S_{g,i}(t) > S_{g,\mathrm{tol}}
    \right\},
    \qquad
    S_{g,\mathrm{tol}} = 10^{-2},
\end{equation}
where $S_{g,i}(t)$ is the free-phase CO$_2$ saturation in cell $i$. All cells meeting this criterion are included, irrespective of their spatial connectivity. The plume center is the weighted average of the cell-centroid coordinates,
\begin{equation}\label{eq:plume-center}
    x_c(t)
    =
    \frac{
        \displaystyle\sum_{i \in \mathcal{P}(t)}
        x_i S_{g,i}(t)V_i
    }{
        \displaystyle\sum_{i \in \mathcal{P}(t)}
        S_{g,i}(t)V_i
    },
    \qquad
    z_c(t)
    =
    \frac{
        \displaystyle\sum_{i \in \mathcal{P}(t)}
        z_i S_{g,i}(t)V_i
    }{
        \displaystyle\sum_{i \in \mathcal{P}(t)}
        S_{g,i}(t)V_i
    },
\end{equation}
where $x_i$ and $z_i$ denote the radial distance and depth of the cell-centroid, respectively, and $V_i$ is the axisymmetric cell volume (Table~\ref{tab:params-2p}). For spatially uniform porosity, these quantities are averages weighted by the volume of free-phase CO$_2$ in each selected cell. They do not account for CO$_2$ density or dissolved CO$_2$. In particular, $x_c$ is the volume-weighted mean radial distance of the plume from the injection axis.

Figure~\ref{fig:2P} relates the saturation snapshots to this two-component QoI for representative permeability realizations. We seek to learn a model of the form~\eqref{eq:goal} that predicts the upward migration and radial spreading of the plume through the evolution of its center coordinates, without requiring the underlying permeability field or the full flow state as inputs.

\subsection{Coupled flow-geomechanical fault response}\label{sec:setup-fault}

Fluid injection raises the pore pressure and perturbs the stress field, which can bring pre-existing faults closer to shear failure, with implications for induced seismicity and for leakage along reactivated faults~\citep{streit2004estimating,cappa2011modeling}. The pressure buildup on a fault depends strongly on its permeability, which is rarely well constrained. We consider CO$_2$ injection into a faulted reservoir--caprock system, using a two-dimensional configuration based on the Cappa--Rutqvist fault-reactivation model~\citep{cappa2011modeling}. 

\begin{figure}[!htbp]
    \centering
    \includegraphics[width=\textwidth]{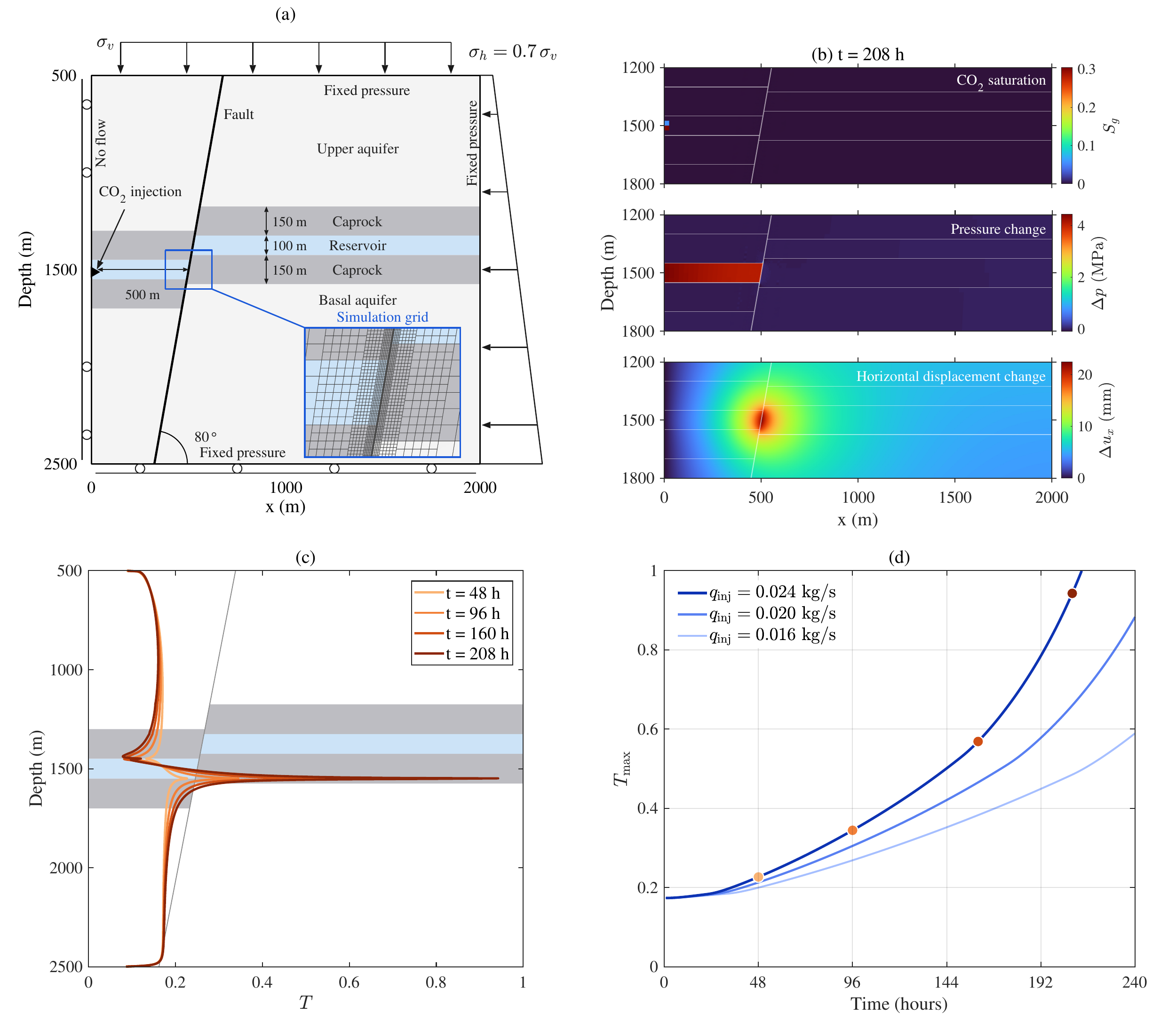}
    \caption{Fault slip tendency under constant-rate CO$_2$ injection (CR2D). (a) Model setup and boundary conditions; the inset shows the simulation grid near the fault. (b) CO$_2$ saturation, pressure change, and horizontal displacement change at $t=208\,\mathrm{h}$ for $k_f=9.97\times10^{-18}\,\mathrm{m^2}$ and $q_{\mathrm{inj}}=0.024\,\mathrm{kg/s}$. (c) Slip-tendency profiles along the fault of the same simulation at $t=48$, $96$, $160$, and $208\,\mathrm{h}$. (d) Maximum slip tendency $T_{\max}$ for the same $k_f$ at three injection rates; dots mark the times of (c).}
    \label{fig:cr2d_spatial_qoi}
\end{figure}

The model is a vertical plane-strain cross-section \(\mathcal D=[0,2000\,\mathrm{m}]\times[500\,\mathrm{m},2500\,\mathrm{m}]\) in horizontal position and depth (see Figure~\ref{fig:cr2d_spatial_qoi}(a)). The cross-section is cut by a fault zone that dips at \(80^\circ\) and passes through \(x=500\,\mathrm{m}\) at a depth of \(1500\,\mathrm{m}\). On the injection (left) side of the fault, a \(100\)m-thick reservoir is confined above and below by caprock layers, which separate it from an upper and a basal aquifer. On the right side of the fault, the same layers are shifted upward by \(125\)m. Initially, the domain is saturated with brine at hydrostatic pressure and is in mechanical equilibrium under gravity, the overburden load, and the imposed horizontal stress. The hydraulic and mechanical boundary conditions are summarized in Table~\ref{tab:params-fault}.

Two-phase flow is governed by Equations~\eqref{eq:2p}, here with a capillary pressure $P_{\mathrm{cap}}(S_g)$ between the free CO$_2$ and brine phases in the caprock and the fault zone, so that $P$ denotes the brine pressure and the free-phase CO$_2$ pressure is $P+P_{\mathrm{cap}}$. The flow is coupled to quasi-static linear poroelastic deformation:
\begin{equation}\label{eq:mech}
    \nabla\cdot\boldsymbol\sigma+\rho_{\mathrm{bulk}}\,\boldsymbol g=\boldsymbol 0,
    \qquad
    \boldsymbol\sigma=\mathbb C:\boldsymbol\varepsilon(\boldsymbol d)-\alpha_{\mathrm B}\,P\,\mathbf I,
    \qquad
    \boldsymbol\varepsilon(\boldsymbol d)
    =\tfrac{1}{2}\left(\nabla\boldsymbol d+\nabla\boldsymbol d^{\top}\right).
\end{equation}
Here, $\boldsymbol d$ is the displacement, $\boldsymbol\varepsilon$ the strain, $\boldsymbol\sigma$ the total stress (tension positive), $\mathbb C$ the isotropic elastic stiffness tensor defined by Young's modulus $E$ and Poisson's ratio $\nu$, $\alpha_{\mathrm B}$ the Biot coefficient, $\rho_{\mathrm{bulk}}$ the bulk density, and $\mathbf I$ the identity tensor. The coupling acts in both directions: the pore pressure enters the stress through the Biot term, while the volumetric strain $\nabla\cdot\boldsymbol d$ changes the pore volume in the accumulation terms of Equations~\eqref{eq:2p}. The state variables are $\mathbf s=(P,S_g,\boldsymbol d)$. The uncertain parameter is the fault permeability, $p_u=k_{f}$, taken as homogeneous and isotropic within the fault zone. Geological uncertainty is represented by varying \(k_f\) between \(10^{-18}\) and \(10^{-16}\,\mathrm{m}^2\). The remaining hydraulic and mechanical properties are held fixed at the values listed in Table~\ref{tab:params-fault}. 

In this scenario \textbf{(CR2D)}, CO$_2$ is injected into the reservoir at the left boundary of the domain for 240 hours at a mass rate that is constant in time. Across the simulations, the injection rate takes one of five values, $p_c = q_{\mathrm{inj}}\in\{0.016,\,0.018,\,0.020,\,0.022,\,0.024\}\,\mathrm{kg/s}$ per meter of out-of-plane thickness.

To assess the effect of CO$_2$ injection on fault stability, we consider the \emph{slip tendency}, defined as the ratio of the shear stress magnitude \(\tau\) to the effective normal stress \(\sigma'_n\) resolved on the fault plane, with compressive normal stress taken as positive. The QoI is the maximum slip tendency over the fault region \(\mathcal D_f\subset\mathcal D\),
\begin{equation}
    Q^n=M(S^n)
    =\max_{\mathbf x\in\mathcal D_f}
    \frac{\tau(\mathbf x,t^n)}
    {\sigma'_n(\mathbf x,t^n)}.
\end{equation}
The detailed derivation and computation of slip tendency can be found in~\citep{cappa2011modeling,lu2025uncertainty}. Figure~\ref{fig:cr2d_spatial_qoi}(b) shows the saturation, pressure, and displacement fields of one realization, which span markedly different spatial scales. Figure~\ref{fig:cr2d_spatial_qoi}(c) shows the slip-tendency profiles along the fault at selected times, while Figure~\ref{fig:cr2d_spatial_qoi}(d) illustrates the temporal evolution of \(T_{\max}\) at three injection rates.
We seek to learn a model of the form~\eqref{eq:goal} that predicts the evolution of the maximum fault slip tendency under different injection rates without requiring the fault permeability or the full hydromechanical state as inputs.

\section{Memory-based surrogate modeling}\label{sec:method}
We use memory-based flow map learning (FML) to construct and assess data-driven surrogates for the selected subsurface QoIs~\citep{fu2020learning,fu2022hidden,chen2025targeted} in the form of~\eqref{eq:goal}. We first review the formulation for partially observed systems and its extension to parametric QoI prediction. We then show how time-independent geological properties can be incorporated as unresolved components of an augmented dynamical system, motivating prediction from QoI histories without explicit geological inputs. A separate surrogate is trained for each numerical case.

\subsection{Preliminary: Parametric Flow Map Learning for QoIs}
FML learns discrete-time evolution maps from trajectory data, with formulations for autonomous and parameter-dependent systems~\citep{qin2019data,qin2021deep}. To introduce its extension to partially observed systems, consider an autonomous dynamical system

\begin{equation}\label{eq:obs-unobs}
\partial_t \Xi = f(\Xi),\quad \Xi \in \mathbb R^d,
\end{equation}
we denote $\Xi = (\Xi_\text{obs},\tilde {\Xi})$, where $\Xi_\text{obs}\in \mathbb R^m$ are the observed variables and $\tilde{\Xi}\in \mathbb R^{d-m}$ are the unresolved variables. When trajectory data are available only on $\Xi_\text{obs}$, which is a subset of the entire state variable $\Xi$, it is possible to model the dynamics of $\Xi_\text{obs}$ without the missing variable $\tilde{\Xi}$ as inputs. The Mori–Zwanzig formalism provides a representation of such dynamical models through an instantaneous term, a memory term, and an unresolved forcing term associated with the hidden initial conditions~\citep{mori1965transport,zwanzig1973nonlinear}. The dependence on past observations is generally nonlinear for nonlinear systems $f$. Motivated by this representation, memory-based FML approximates the observed dynamics using a learned map of a finite observation history~\citep{fu2020learning}:
\begin{equation}\label{eq:fml-partial}
    \Xi_\text{obs}^{n+1} \approx N(\Xi_\text{obs}^n,\Xi_\text{obs}^{n-1},\cdots, \Xi_\text{obs}^{n-n_M}),\quad n\geq n_M.
\end{equation}
Here \(\Xi_\text{obs}^n = \Xi_\text{obs}(t^n)\), and $n_M\geq 0$ counts the previous observations included in addition to the current observation. The input history therefore contains $n_M+1$ samples. The learned map $N:\mathbb R^{m\times (n_M+1)}\to \mathbb R^m$ is the flow map with memory $n_M$, approximating the combined reduced evolution. This finite-history representation assumes that the selected history contains sufficient information for prediction over the regime of interest; its adequacy must be assessed numerically as the length of $n_M$ is problem dependent in general. The special case of $n_M = 0$ corresponds to the learning of an autonomous system when all the state variables $\Xi$ are observed~\citep{qin2019data}. The memory-based FML structure~\eqref{eq:fml-partial} has been shown to model a wide class of partially observed systems.

For the subsurface prediction problem, the QoIs defined in Equations~\eqref{eq:qoi}--\eqref{eq:qoi-dis} play the role of the observed variables. Our previous work~\citep{lu2025uncertainty} used memory-based parametric FML to predict subsurface QoIs while retaining the time-independent parameters as explicit inputs:
\begin{equation}
Q^{n+1} \approx G\big(Q^n, Q^{n-1}, \ldots, Q^{n-n_M}; u\big),
\label{eq:phi_qoi_mem}
\end{equation}
where $u$ represents the time-independent parameters defined in~\eqref{eq:fm}, supplied during both training and prediction. In this setting, the full system state $S$ evolves according to a coupled multiphase flow and geomechanics model with $N_S \sim \mathcal{O}(10^5)$, whereas the QoIs are defined within the fault zone with dimensionality $N_Q \sim \mathcal{O}(1)$.
The FML-based surrogate model for~\eqref{eq:phi_qoi_mem} enables efficient uncertainty quantification and sensitivity analysis that would otherwise be computationally prohibitive, allowing rapid prediction of QoIs relevant to fault instability and fluid leakage.

\subsection{Flow map learning with hidden heterogeneous fields}
We now consider the setting in which the time-independent parameters $u$ are not supplied to the surrogate. Following the hidden-parameter FML formulation and the augmented-state argument in~\citep{fu2022hidden,chen2025targeted}, we can incorporate these parameters as unresolved components of an augmented dynamical system. We first consider a fixed operational control setting and suppress its value in the notation; time-varying controls are included below.

The time-independent parameters \(p_u\) may include spatially heterogeneous geological properties, such as permeability. These properties can differ across realizations but remain fixed in time within each realization. To incorporate them into the augmented dynamical system, we assign them the evolution equation
\begin{equation}
\partial_t p_u(\mathbf x)=0.
    \label{eq:static-geology}
\end{equation}

Assuming $\mathcal M$ is continuously differentiable with respect to $\mathbf s$, equations~\eqref{eq:qoi} and~\eqref{eq:pde} give
\begin{equation}
    \partial_t \mathbf q
    =D\mathcal M(\mathbf s)[\partial_t\mathbf s]
    =D\mathcal M(\mathbf s)\left[
      (\mathcal F_1(\mathbf s;p),\ldots,
       \mathcal F_{N_\text{sv}}(\mathbf s;p))^\top\right].
    \label{eq:qoi-chain-rule}
\end{equation}
Here \(D\mathcal M(\mathbf s)[\,\cdot\,]\) denotes the derivative of the observation functional applied to a state perturbation. This chain-rule representation assumes a differentiable QoI map. For QoIs involving maxima or saturation thresholds, it serves only as a formal motivation; the discrete learning formulation below uses QoI trajectories directly and does not require evaluating derivatives of the observation map.

Now including the static parameters in the augmented state
$\xi=(\mathbf s^\top,\mathbf q^\top,p_u^\top)^\top$ yields the formal system
\begin{equation}
    \partial_t\xi
    =\partial_t\begin{bmatrix}
        \mathbf s\\ \mathbf q\\ p_u
      \end{bmatrix}
    =\begin{bmatrix}
        (\mathcal F_1(\mathbf s;p),\ldots,
         \mathcal F_{N_\text{sv}}(\mathbf s;p))^\top\\
       D\mathcal M(\mathbf s)\left[
      (\mathcal F_1(\mathbf s;p),\ldots,
       \mathcal F_{N_\text{sv}}(\mathbf s;p))^\top\right]\\
        0
      \end{bmatrix}.
    \label{eq:augmented-hidden-system}
\end{equation}
The zero component expresses the temporal constancy of the geological parameters, whose values nevertheless influence the physical-state and QoI dynamics. After spatial discretization, the augmented state consists of the physical-state vector \(S\), the QoI vector \(Q\), and the time-independent parameter vector \(u\). Under the fixed-control setting considered here, this system has the form of Equation~\eqref{eq:obs-unobs}, with \(Q\) as the observed variables \(\Xi_{\mathrm{obs}}\) and \((S, u)\) as the unresolved variables \(\tilde{\Xi}\). Applying the finite-history approximation in~\eqref{eq:fml-partial} to the observed components gives

\begin{equation}\label{eq:goal-fml}
    Q^{n+1}\approx
    G\big(Q^n,Q^{n-1},\ldots,Q^{n-n_M}\big).
\end{equation}
This is a discrete flow-map approximation over $\Delta t$, rather than a learned expression for the instantaneous derivative $dQ/dt$. Unlike the parametric formulation~\eqref{eq:phi_qoi_mem}, it does not take \(u\) as an explicit input; for the fixed-control setting considered here, prediction is conditioned solely on the QoI history. The learned map therefore predicts the effects of unresolved states and uncertain parameters without reconstructing those states or estimating the parameter values. When operational controls vary in time, their known values are included alongside the QoI history:
\begin{equation}\label{eq:goal-fml-c}
    Q^{n+1}\approx
    G\big(Q^n,Q^{n-1},\ldots,Q^{n-n_M},
          c^n,c^{n-1},\ldots,c^{n-n_M}\big).
\end{equation}
The QoI and control histories are time-aligned, and the control input needed for each prediction step is usually known. The following subsections describe the construction of the training data and the approximation of \(G\).

\subsubsection{Data Preparation}\label{sec:data-prep}

Given $N_\text{mc}$ training trajectories of QoI data retained after any case-specific selection, we write
\begin{equation}\label{eq:train-data}
    \begin{aligned}
        &Q^0(u_{1}), \cdots,Q^{L_1-1}(u_{1}),\\
        &Q^0(u_{2}), \cdots,Q^{L_2-1}(u_{2}),\\
        &\cdots\\
        &Q^0(u_{N_\text{mc}}), \cdots,Q^{L_{N_\text{mc}}-1}(u_{N_\text{mc}}),\\
    \end{aligned}
\end{equation}
where $\{u_{j}\}_{j=1}^{N_\text{mc}}\subset \Omega_u$ are sampled parameter values in the domain of interest for $u$, and $L_j$ is the number of retained samples in trajectory $j$. The argument \(u_j\) identifies the geological realization that generated the trajectory; its value is not included in the surrogate inputs during training or prediction. The retained samples are indexed from zero, irrespective of their physical reporting times. If the control is active and time-dependent, the dataset~\eqref{eq:train-data} is accompanied by the corresponding control sequences ${c_{j}(t)}$ for each trajectory $j$:
\begin{equation}\label{eq:train-control}
    \begin{aligned}
        &c_{1}^0, \cdots,c_{1}^{L_1-1},\\
         &c_{2}^0, \cdots,c_{2}^{L_2-1},\\
        &\cdots\\
         &c_{N_\text{mc}}^0, \cdots,c_{N_\text{mc}}^{L_{N_\text{mc}}-1},\\
    \end{aligned}
\end{equation}
These data can be obtained either from full-order simulations of~\eqref{eq:qoi-true}---through forward modeling~\eqref{eq:fm} followed by postprocessing~\eqref{eq:qoi-dis}---or from experimental measurements of physical assets under varying system conditions and operating conditions.

In practice, we extract \emph{bursts} of length $n_\text{data}=n_M+1+n_R$ from each trajectory in~\eqref{eq:train-data}. Each burst contains $n_M+1$ QoI samples for the initial input history, followed by $n_R\geq 1$ recurrent prediction targets used in the loss function (Section~\ref{sec:loss}). Thus, $n_M$ counts the past observations in addition to the current observation, while $n_R$ counts the training prediction steps. Neither quantity limits the subsequent forecast horizon. The training dataset consists of
\begin{equation}\label{eq:train-data2}
    \{Q^0_{(k)}(u_{j}),\cdots, Q_{(k)}^{n_M+n_R}(u_{j})\},\quad k= 1,\cdots, n_\text{burst}^{(j)}, \quad j = 1,\cdots, N_\text{mc}.
\end{equation}
Here $Q_{(k)}^0(u_j)$ is the first sample of burst $k$ from trajectory $j$, and $Q_{(k)}^1(u_j),\ldots,Q_{(k)}^{n_M+n_R}(u_j)$ are the consecutive samples that follow it. A burst must lie entirely within the retained interval. Trajectories shorter than $n_\text{data}$ provide no training bursts and are excluded from $N_\text{mc}$; hence $L_j\geq n_\text{data}$ for every included trajectory.

For each included trajectory, we select $n^{(j)}_\text{burst}\geq 1$ bursts by sampling starting indices uniformly from the valid range $0,\ldots,L_j-n_\text{data}$. Thus, $n_\text{burst}^{(j)}$ is the number of training bursts drawn from each trajectory, rather than a temporal window length. When time-dependent controls are active, the required control sequence for each burst is
\begin{equation}\label{eq:train-control2}
    \{c^0_{(k)},\cdots, c_{(k)}^{n_M+n_R-1}\},\quad k= 1,\cdots, n_\text{burst}^{(j)}
\end{equation}
with the same starting index as its QoI burst. At each prediction step, the control history $(c^n,\ldots,c^{n-n_M})$ and the QoI history $(Q^n,\ldots,Q^{n-n_M})$ are time-aligned and both contain $n_M+1$ samples. Advancing these histories through $n_R$ recurrent steps requires $n_M+n_R$ control samples in total; the last QoI sample is a target and requires no additional control value. A constant control may be stored once because its repeated history entries are identical. 

The total number of training samples in~\eqref{eq:train-data2} is therefore $N_\text{data} = \sum_{j=1}^{N_\text{mc}}n_\text{burst}^{(j)}$. On one hand, increasing the value of $n_\text{burst}^{(j)}$ for each trajectory $j$  can boost the size of the training data set~\eqref{eq:train-data2}. On the other hand, the $n_\text{burst}^{(j)}$ bursts from the same trajectory in the raw data set~\eqref{eq:train-data} represent a set of highly clustered entries in the domain. This situation is unfavorable for robust function approximation and
 thus a smaller $n_\text{burst}^{(j)}$ is preferred if the raw data set~\eqref{eq:train-data} is easy to generate (i.e., if one can afford a large $N_\text{mc}$). We refer the reader to~\citep{chen2025targeted,churchill2023flow} for general guidance on sampling strategies for constructing training data. In this study, given a fixed computational budget for generating the trajectories in~\eqref{eq:train-data}, we control the size of the training dataset~\eqref{eq:train-data2} by specifying a sampling fraction \(f_{\mathrm{samp}}\in(0,1]\), which represents the fraction of eligible burst starting positions selected from each trajectory. Accordingly, the number of training bursts extracted from trajectory \(j\) is
\begin{equation}
n_{\mathrm{burst}}^{(j)}
\approx f_{\mathrm{samp}}(L_j-n_{\mathrm{data}}+1).
\end{equation}
 
\subsubsection{Loss Function}\label{sec:loss}
First, we consider the \emph{single-step loss function}, corresponding to $n_R = 1$. 
Given the training dataset~\eqref{eq:train-data2}, the learning objective is to identify a mapping 
$G: \mathbb{R}^{(n_M+1)\times N_Q} \to \mathbb{R}^{N_Q}$ 
(as defined in~\eqref{eq:goal-fml}), which advances the QoI one time step forward based on its current value and the previous $n_M$ values. 
This can be formulated as the minimization of the mean-squared error (MSE) loss:
\begin{equation}\label{eq:ss-loss}
    \min_{\Theta}\;
    \frac{1}{N_\text{data}}
    \sum_{j = 1}^{N_\text{mc}} 
    \sum_{k = 1}^{n_\text{burst}^{(j)}}
    \Big\|
        Q^{n_M+1}_{(k)}(u_{j})
        - G_{\Theta}\!\left(
            Q^{n_M}_{(k)}(u_{j}), \ldots, Q^{0}_{(k)}(u_{j})
        \right)
    \Big\|^2,
\end{equation}
where $\Theta$ denotes the vector of trainable parameters that characterize the candidate function $G$.

When the control input is active, each training sample is paired with its corresponding control sequence, as discussed in Section~\ref{sec:data-prep}. 
In this case, the learning objective becomes finding 
\(
    G: \mathbb{R}^{(n_M+1)\times (N_Q + N_c)} \to \mathbb{R}^{N_Q},
\)
as defined in~\eqref{eq:goal-fml-c}. 
The corresponding MSE loss is written as
\begin{equation}\label{eq:ss-loss-c}
    \min_{\Theta}\;
    \frac{1}{N_\text{data}}
    \sum_{j = 1}^{N_\text{mc}} 
    \sum_{k = 1}^{n_\text{burst}^{(j)}}
    \Big\|
        Q^{n_M+1}_{(k)}(u_{j})
        - G_{\Theta}\!\left(
            Q^{n_M}_{(k)}(u_{j}), \ldots, Q^{0}_{(k)}(u_{j}),
            c^{n_M}_{(k)}, \ldots, c^{0}_{(k)}
        \right)
    \Big\|^2,
\end{equation}
where $c^n_{(k)}$ denotes the control inputs associated with the same time window as $Q^{n}_{(k)}(u_{j})$.

To train the model for recursive forecasting, we use a recurrent multi-step loss~\citep{churchill2023flow,chen2025targeted}. For each training burst, we initialize the input history with the observed QoIs and recursively apply the current network \(G_{\Theta}\) for \(n_R\) prediction steps. For a trajectory $j$, we denote the resulting predictions by \(\tilde Q\):
\begin{equation}\label{eq:fml-pred}
\begin{aligned}
&\tilde{Q}^0_{(k)} = Q^0_{(k)}(u_{j}),\quad \ldots ,\quad\tilde{Q}^{n_M}_{(k)} = Q^{n_M}_{(k)}(u_{j}),\\
&\tilde{Q}^{n+1}_{(k)} = G_\Theta\left(\tilde{Q}^{n}_{(k)},\ldots , \tilde{Q}^{n-n_M}_{(k)}\right),\quad \text{or}\quad G_\Theta\left(\tilde{Q}^{n}_{(k)},\ldots , \tilde{Q}^{n-n_M}_{(k)},c_{(k)}^n,\ldots,c_{(k)}^{n-n_M}\right),
\end{aligned}
\end{equation}  
for \(n = n_M,\ldots ,n_M+n_R-1\).
The averaged loss against $Q^{n_M+1}_{(k)}(u_j),\ldots , Q^{n_M+n_R}_{(k)}(u_j)$ is then computed and~\eqref{eq:ss-loss} is generalized to
\begin{equation}\label{eq:ms-loss}
\min_{\Theta}\frac{1}{N_\text{data}n_R}\sum_{j = 1}^{N_\text{mc}}\sum_{k = 1}^{n_\text{burst}^{(j)}}\sum_{n=1}^{n_R}\left\| Q^{n_M+n}_{(k)}(u_{j})-\tilde{Q}^{n_M+n}_{(k)}(u_{j})\right\|^2.
\end{equation}

% Author check retained from the supplied source: confirm whether ensemble averaging was used.
\subsubsection{Deep Neural Networks}
\begin{figure}[h!]
    \centering
    \begin{tikzpicture}[>=latex,thick,scale=1.0]
    
    \tikzstyle{block} = [draw, rectangle, minimum width=2cm, minimum height=4cm]
    \tikzstyle{input} = [draw, rectangle, rounded corners=2pt, dashed, minimum width=1.5cm, minimum height=3.6cm]
    \tikzstyle{nodecircle} = [
        draw,
        circle,
        minimum size=1.2cm,
        inner sep=0pt,
        text width=1cm,
        align=center
    ]

    \node[draw, minimum width=3.0cm, minimum height=1cm, label=above:Input, color=black]  at (0,1) {$Q^n,\cdots,Q^{n-n_M}$};

    \node[draw, dashed, minimum width=3.0cm, minimum height=1cm, label=above:Control Input, color=black]  at (0,-1) {$c^n,\cdots,c^{n-n_M}$};

    \node[draw, dashed, minimum width=4.0cm, minimum height=3.6cm, label=below:$G_\Theta$, color=blue!60] (NN) at (4.8,0) {};
    \fill[blue!40]   (3.6,-1.5) rectangle (3.8,1.5);
    \fill[teal!40]   (4.2,-1.5) rectangle (4.4,1.5);
    \fill[orange!40] (5.2,-1.5) rectangle (5.4,1.5);
    \fill[purple!40] (5.8,-1.5) rectangle (6.0,1.5);
    \node at (4.8,0) {$\cdots$};

    \node[nodecircle, right=0.8cm of NN, label=above:Output] (xout) {$\tilde{Q}^{n+1}$};

    \draw[->] (1.5,1) -- (2.8,1);
    \draw[->] (1.5,-1) -- (2.8,-1);

    \draw[->] (NN.east) -- (xout.west);

    \end{tikzpicture}
    \caption{Illustration of FML neural network architecture (adapted from~\cite{chen2025targeted}).}
    \label{fig:DNN}
\end{figure}
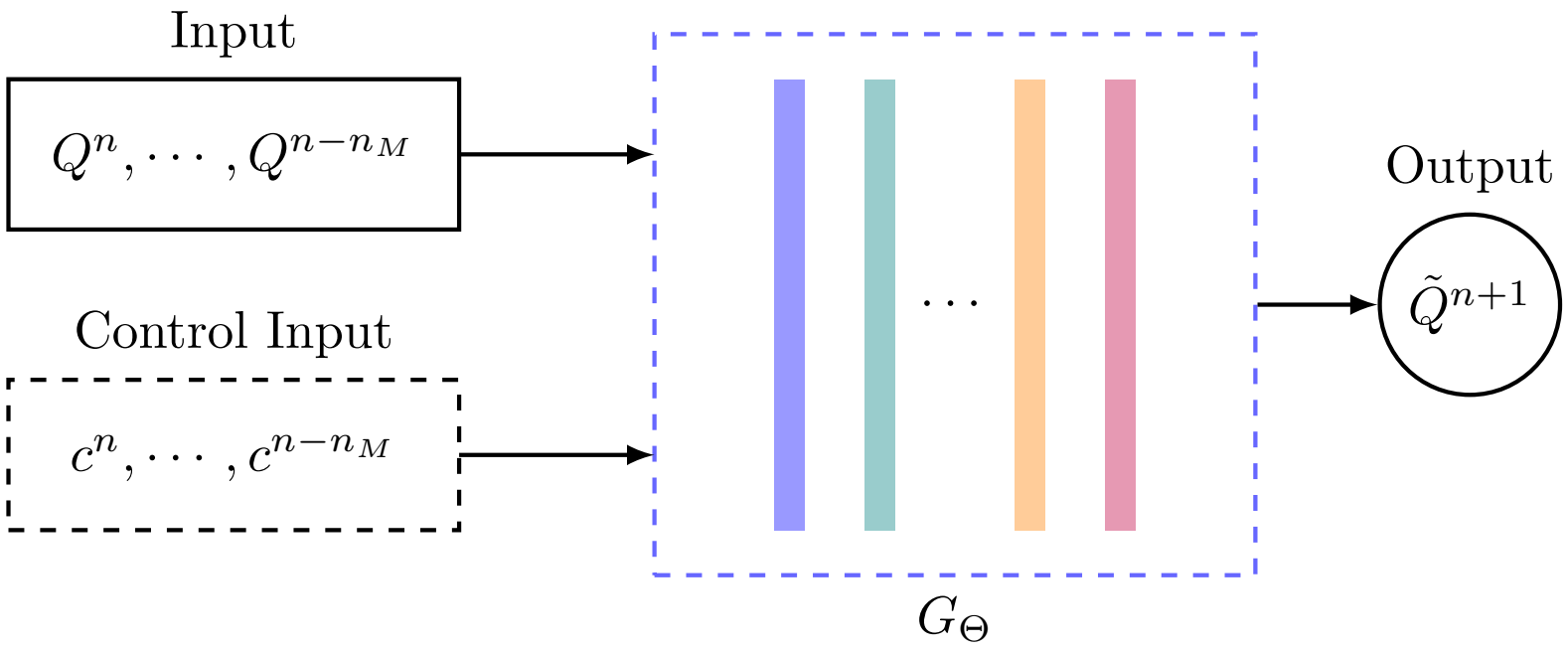

To numerically approximate $G$, we choose $G_\Theta$ to be a deep neural network (DNN), where $\Theta$ represents the parameters (i.e., weights and biases) of the network. The DNN training is thus conducted by solving~\eqref{eq:ms-loss} for the parameters $\Theta$. The DNN structure for FML is illustrated in Figure~\ref{fig:DNN}. There is no need for specialized neural network architectures and details on our choice of network architecture are given in Section~\ref{sec:results}.  Ensemble averaging can reduce prediction variability associated with random initialization and stochastic optimization~\citep{churchill2023robust}. When used, independently trained networks advance the same input history, and their predictions are averaged at each time step. The averaged prediction is then appended to the shared history for the next step. In this study, however, we use a single trained network for each case, without ensemble averaging.

\subsubsection{Predictive Model for QoIs}\label{sec:prediction}
For a given case, minimization of the loss function~\eqref{eq:ms-loss} over its training dataset~\eqref{eq:train-data2} yields a trained set of parameters $\Theta^*$ for the FML model $G_\Theta$. 
The resulting trained model serves as a predictive and analytical tool for the QoI dynamics, without the need to perform full-order simulations of~\eqref{eq:qoi-true}. 
More specifically, the predictive QoI model can be written as
\begin{equation}\label{eq:fml-pred2}
\begin{aligned}
&\tilde{Q}^{n+1}
=
\begin{cases}
G_{\Theta^*}\!\left(\tilde{Q}^n,\ldots,\tilde{Q}^{n-n_M}\right),
& \text{fixed controls},\\
G_{\Theta^*}\!\left(\tilde{Q}^n,\ldots,\tilde{Q}^{n-n_M},
c^n,\ldots,c^{n-n_M}\right),
& \text{time-varying controls},
\end{cases}\\
&\tilde{Q}^n=Q^n,\qquad n=0,\ldots,n_M.
\end{aligned}
\end{equation}

Given a time series of QoIs $Q^0 ,\ldots , Q^{n_M}$ as ``initial conditions,'' the trained FML model~\eqref{eq:fml-pred2} can be iteratively advanced in time---analogous to a multi-step time integrator---to predict future QoI states. 
These initial conditions may originate either from high-fidelity simulations of~\eqref{eq:qoi-true} or from measurements collected from the physical assets. Here and below, $\tilde{Q}^n$ denotes a model prediction, while $Q^n$ denotes a reference or supplied observation. Prescribed control values remain available throughout the forecast. For a control fixed throughout a case, its constant value is suppressed in the first branch of~\eqref{eq:fml-pred2}; when supplied to the network, it is stored once rather than repeated.

Importantly, the predictive model~\eqref{eq:fml-pred2} does \emph{not} take the parameters $u$ as explicit inputs. 
Instead, the initial QoI history conditions the forecast on the observed response of the underlying realization. Under suitable observability and finite-memory approximation assumptions, this history can carry information about both unresolved states and the effects of $u$. The trained model uses that information to predict future QoIs, without explicitly estimating $u$. Histories that do not distinguish dynamically different realizations can still lead to ambiguous forecasts.

\section{Results and discussion}\label{sec:results}
We evaluate four independently trained FML surrogates described above for the subsurface prediction problems (CI1P, PI1P, CI2P, CR2D) described in Section~\ref{sec:problem}. The overall training design and evaluation protocol are presented first, followed by the implementation details and results for each case.

All training data and reference simulations are generated using the MATLAB Reservoir Simulation Toolbox (MRST)~\citep{lie2019introduction}. For each geological realization and prescribed injection schedule, we solve the corresponding flow or coupled flow--geomechanics model and extract the QoIs at the reporting times. The resulting QoI trajectories and, where applicable, control sequences form the training and test datasets. The uncertain geological properties and full-state variables are not supplied to the FML surrogates during either training or test prediction.

Table~\ref{tab:case-overview} summarizes the training configuration for the four cases using the notation of Section~\ref{sec:data-prep}. Each training burst consists of $n_M+1$ consecutive QoI observations followed by $n_R$ recurrent prediction targets. For each training trajectory, burst starting positions are randomly sampled by a fraction $f_{\mathrm{samp}}$ from all eligible positions within the retained interval. 

\begin{table}[htbp]
\centering
\small
\setlength{\tabcolsep}{5pt}
\begin{tabular}{lccccccc}
\hline
Case & Target QoI & Injection control & $n_M+1$ & $n_R$ & \makecell{Control\\samples} & $N_\text{mc}$ &\(f_{\mathrm{samp}}\) \\
\hline
CI1P & $q_{\mathrm{prod}}$ & Constant rate & 20 & 1 & 1 & 19,900 & 20\% \\
PI1P & $q_{\mathrm{prod}}$ & Time-varying & 20 & 1 & 20 & 19,900 & 20\% \\
CI2P & $(x_c,z_c)$ & Constant rate & 40 & 20 & 1 & 19,900 & 80\%\\
CR2D & $T_{\max}$ & Constant rate$^{\ast}$ & 40 & 20 & 1 & 9,900 & 80\% \\
\hline
\end{tabular}
\caption{Training configurations for the four FML surrogates. $^{\ast}$For (CR2D), the injection rate is constant in time but takes one of five values across realizations.}\label{tab:case-overview}
\end{table}

\begin{figure}[htbp]
    \centering
    \includegraphics[width=\textwidth]{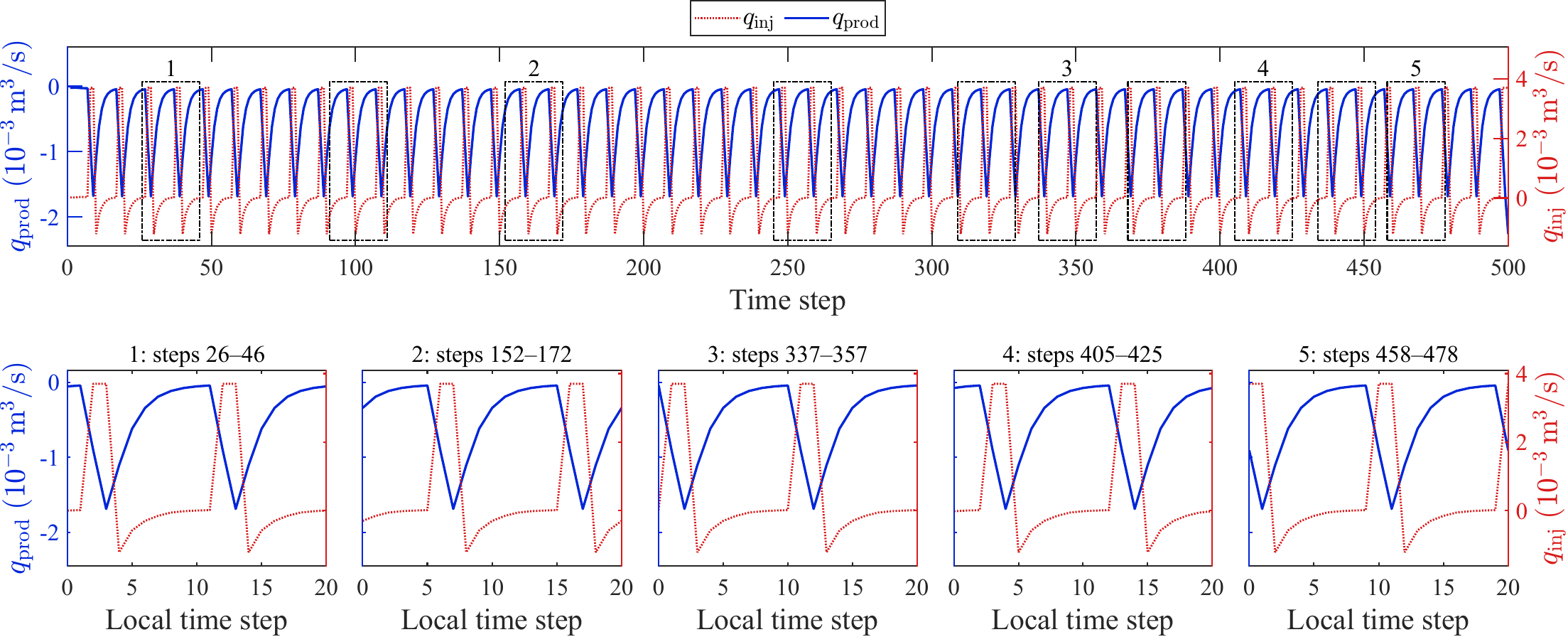}
    \caption{Illustration of training burst sampling for (PI1P). Injection and production rates for a representative permeability realization (top) and enlarged views of the five selected training bursts indicated by dashed boxes (bottom).}
    \label{fig:part_demo}
\end{figure}

Figure~\ref{fig:part_demo} illustrates the sampling of training bursts from a representative producer water-rate trajectory in the (PI1P) case. The dashed boxes in the upper panel highlight five randomly selected bursts, which are shown individually in the lower panels. Each burst consists of \(n_M+1=20\) consecutive observations of the producer water rate, together with the corresponding injection rates as control inputs, followed by \(n_R=1\) prediction target.

For each case, we evaluate the trained FML surrogate on $N_\text{test} =100$ held-out trajectories. Each forecast starts from the supplied QoI history and proceeds recursively according to~\eqref{eq:fml-pred2}, with the corresponding control inputs provided where applicable. Prediction accuracy is measured using the relative discrete $L^2$ error:
\begin{equation}
    E_j
    =
    \left[
        \frac{
            \displaystyle\sum_{n=0}^{L_j-1}
            \left\|\tilde{Q}^n(u_j)-Q^n(u_j)\right\|_2^2
        }{
            \displaystyle\sum_{n=0}^{L_j-1}
            \left\|Q^n(u_j)\right\|_2^2
        }
    \right]^{1/2},\quad j = 1, \cdots, N_\text{test},
    \label{eq:relative_l2_error}
\end{equation}
where $Q^n(u_j)$ and $\tilde{Q}^n(u_j)$ denote the reference and predicted QoIs, respectively, at time $t^n$ of test trajectory $j$, and $L_j$ is the length of the testing trajectory. The Euclidean norm $\|\cdot\|_2$ reduces to the absolute value for scalar QoIs.  The selection of trajectory lengths and QoI transformations for each case is described in the following subsections. 

We assess the computational efficiency using the same $100$ test trajectories. For each trajectory, FML predicts the QoIs directly from the supplied initial QoI history and available control inputs, without explicit knowledge of the underlying geological properties. The online speedup is defined as
\begin{equation}
    \text{Speedup}
    =\frac{t_{\mathrm{MRST}}}{t_{\mathrm{FML}}}.
    \label{eq:computational_speedup}
\end{equation}
where $t_{\mathrm{MRST}}$ and $t_{\mathrm{FML}}$ denote the average wall-clock time for full-order simulation and QoI extraction and for FML prediction, respectively. The latter excludes offline training and assumes that the initial QoI histories are available.

\subsection{Single-phase well production}\label{sec:results-1P}
For the single-phase flow problem described in Section~\ref{sec:setup-1P}, we discretize the reservoir of unit thickness on a uniform \(32\times32\) Cartesian grid, with the injector and producer located in the southwest and northeast corner cells, respectively. A scalar permeability value is assigned to each cell, giving a discrete uncertain parameter vector \(u\in\mathbb{R}^{1024}\). We use the single-phase compressible-flow model \texttt{WaterModel} in MRST to solve Equation~\eqref{eq:1p} for the evolution of the water pressure field \(S^n\in\mathbb{R}^{1024}\). The time step is \(\Delta t=0.3\) day for (CI1P) and \(\Delta t=1\) day for (PI1P), giving 100 and 500 reporting times, respectively. At each reporting time, the scalar QoI \(Q^n=q_{\mathrm{prod}}^n\) is computed by the well model from the reservoir pressure and the permeability of the producer cell.

Before training, producer water rates ($Q<0$) are transformed as $\ell=-\ln(-Q+\varepsilon)$, with $\varepsilon=10^{-5}$, to compress their dynamic range. The injection-rate input is transformed using the signed logarithm $\mathrm{sign}(q_\text{inj})\ln(1+|q_\text{inj}|)$. The transformed inputs are standardized and min-max scaled to $[0,1]$, using statistics computed from the training datasets. Training and recursive prediction are performed in the transformed coordinates, and predictions are converted back to physical units for visualization and error evaluation. For both (CI1P) and (PI1P), we employ fully connected neural networks with $n_{\mathrm{hidden}}=3$ hidden layers, $n_{\mathrm{nodes}}=10$ neurons per layer, and ReLU activation functions. The networks are trained using the \texttt{Adam} optimizer with a learning rate of $10^{-4}$ and a batch size of $256$.  As summarized in Table~\ref{tab:case-overview}, the first 20 production-rate observations are supplied as the initial history for each test trajectory, and the following 80 time steps are predicted recursively, that is, up to day 30 for (CI1P) and up to day 100 for (PI1P), respectively.

\begin{figure}[htbp]
    \centering
    \includegraphics[width=0.48\textwidth]{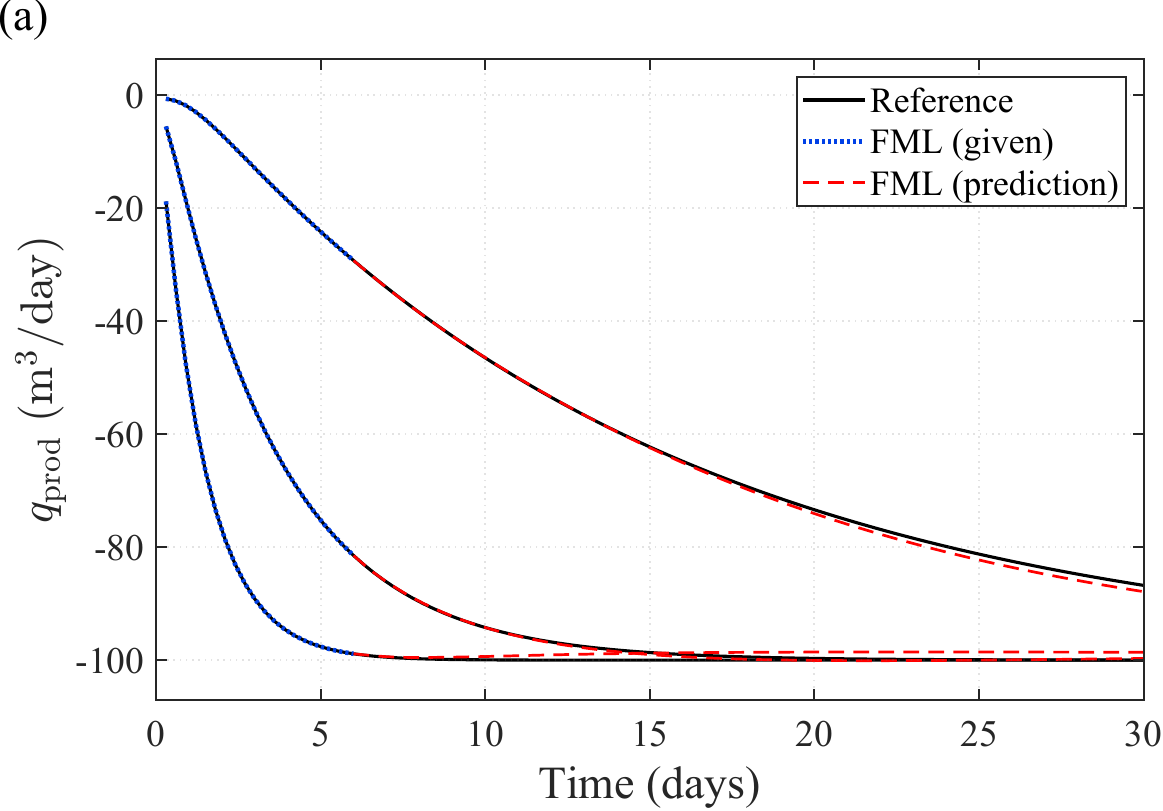}
    \includegraphics[width=0.48\textwidth]{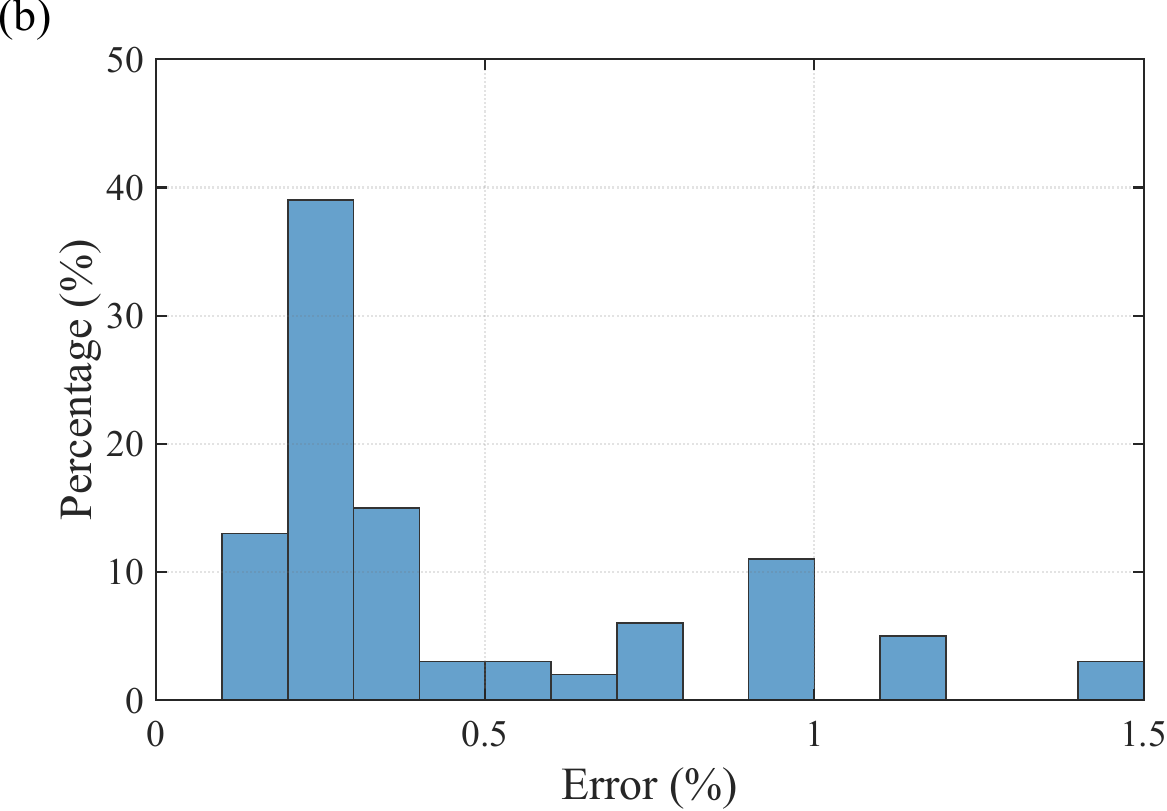}
\caption{Producer water rate under constant-rate injection
(CI1P). (a) MRST reference trajectories (solid black lines) and recursive
FML predictions (dashed red lines) for three representative test
realizations. The initial histories are shown in blue.
(b) Distribution of relative $L^2$ errors
over 100 test realizations. }
\label{fig:CI1P_pred_error}
\end{figure}

Figure~\ref{fig:CI1P_pred_error}(a) compares the FML predictions with the reference solutions for three representative test realizations under constant-rate injection. As expected from mass conservation in a reservoir with impermeable boundaries, the production rates approach the prescribed injection rate in magnitude. However, the time required to reach steady state varies substantially across permeability realizations. For example, at the end of the initial six-day observation period, one realization has nearly reached steady state, while the magnitude of the production rate for another is only about one-third of the injection rate. The FML surrogate accurately captures these distinct transient responses from the initial production-rate histories, without knowledge of the underlying permeability or pressure fields.
Figure~\ref{fig:CI1P_pred_error}(b) shows that the relative errors are below $1\%$ for most of the 100 test realizations, with a maximum error of approximately $1.5\%$.

\begin{figure}[htbp]
    \centering
    \includegraphics[width=0.48\textwidth]{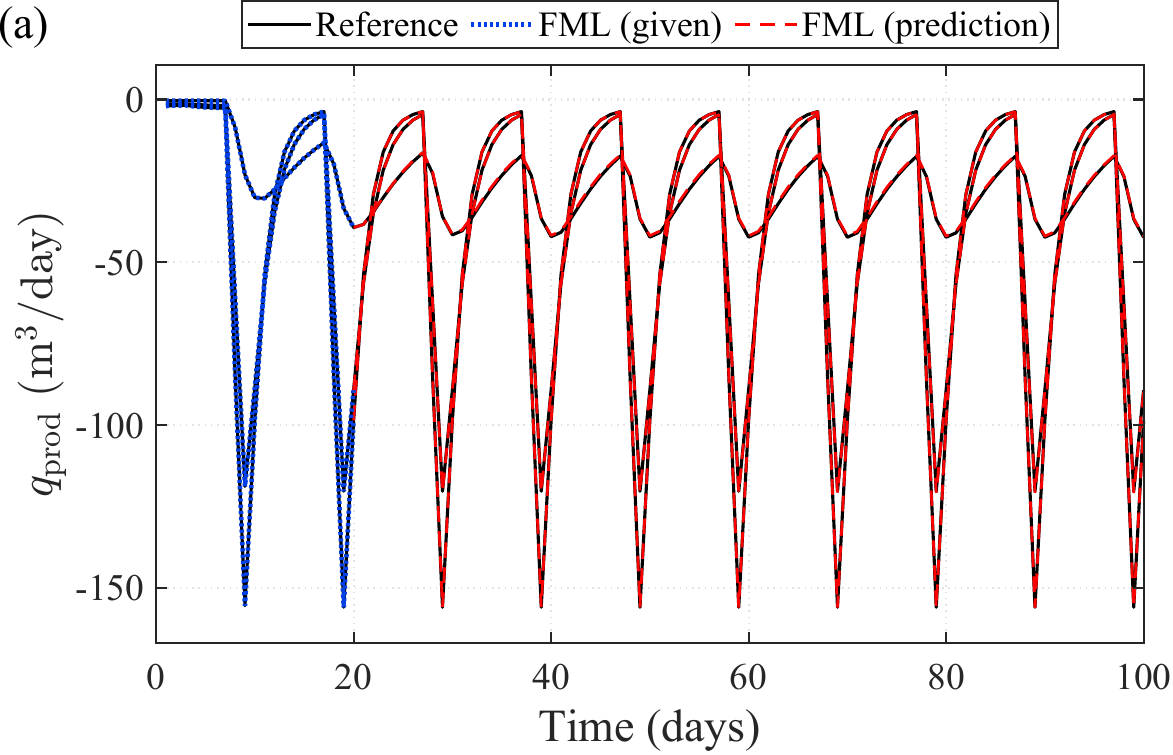}
    \includegraphics[width=0.48\textwidth]{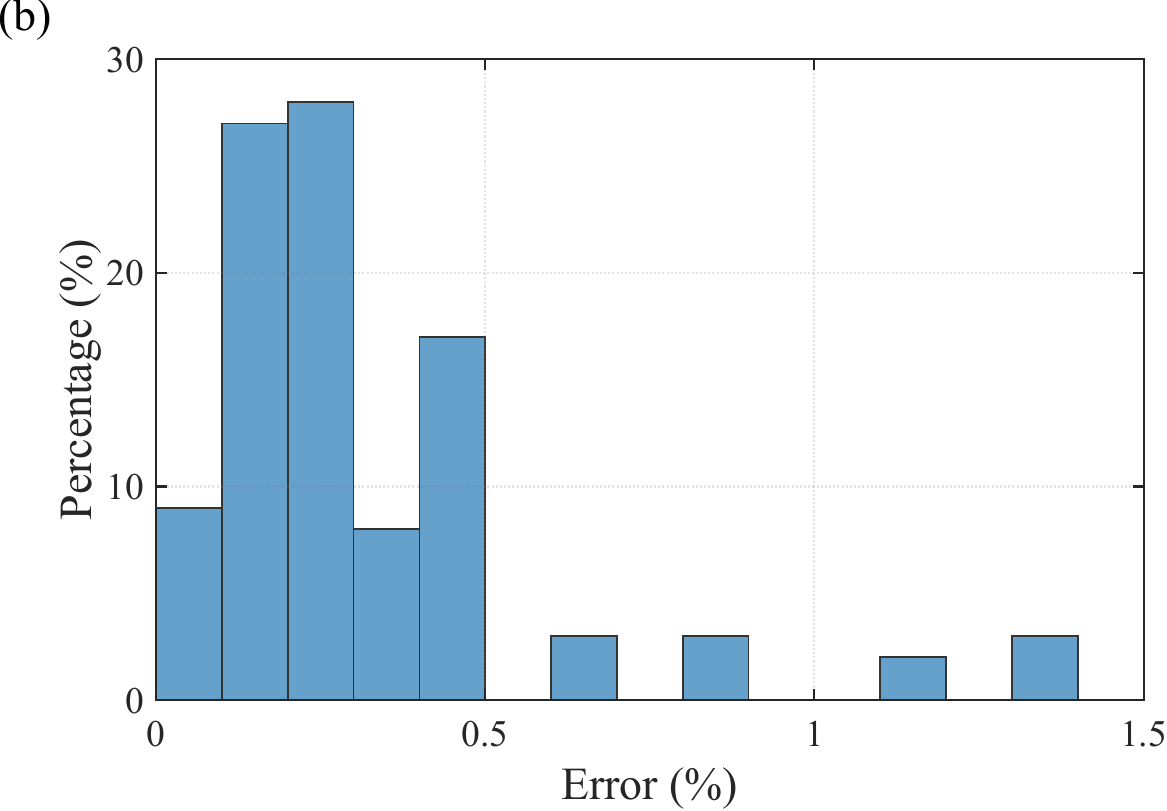}
    \caption{Producer water rates under time-varying injection control (PI1P). (a) MRST reference trajectories (solid black lines) and recursive FML predictions (dashed red lines) for three representative permeability realizations. The initial histories are shown in blue. (b) Distribution of relative $L^2$ errors over  100 test realizations. }
    \label{fig:PI1P_pred_error}
\end{figure}

Figure~\ref{fig:PI1P_pred_error}(a) shows the corresponding results under time-varying injection control. For (PI1P), the injection-rate sequence \(c^n=q_{\mathrm{inj}}(t^n)\) associated with each permeability realization is supplied to the FML surrogate throughout the forecast. Recall that the injection rate is prescribed during rate-controlled periods and computed by the well model during pressure-controlled periods (Section~\ref{sec:setup-1P}).
 Although the operating schedule is identical across permeability realizations, the response amplitudes and recovery rates differ
substantially. Given the initial production-rate histories, the FML surrogate accurately captures these differences over successive cycles, with no pronounced accumulation of phase error over the displayed interval. As shown in Figure~\ref{fig:PI1P_pred_error}(b),  the relative $L^2$ errors are below $0.6\%$ for most test realizations, with a maximum error of approximately $1.5\%$. These results extend the assessment from smoothly evolving
transients like (CI1P) to repeatedly forced responses, within the tested periodic schedule and displayed longer forecast horizon.

\subsection{Two-phase CO$_2$ plume migration}\label{sec:results-2P}
For the two-phase flow problem described in Section~\ref{sec:setup-2P}, we discretize the axisymmetric cross-section on a uniform \(64\times64\) Cartesian grid with cells of size \(1\,\mathrm{m}\times1\,\mathrm{m}\). To account for axisymmetry, the volume associated with cell \(i\) is \(V_i=2\pi x_i A_i\), where \(A_i\) is the cell area in the \(x\)–\(z\) cross-section and \(x_i\) is the radial coordinate of its centroid. Face areas are scaled accordingly. A scalar permeability value is assigned to each cell, giving a discrete uncertain parameter vector \(u\in\mathbb{R}^{4096}\). We use the \texttt{black-oil} model with CO$_2$ dissolution in MRST to solve Equation~\eqref{eq:2p} with a uniform time step of \(\Delta t=1\) day, giving 200 reporting times.

Since CO$_2$ can leave the domain through the open outer boundary, we retain only the portion of each trajectory before the plume reaches this boundary. Specifically, we discard all samples starting from the first reporting time at which free-phase CO$_2$ is detected (\(S_g>10^{-4}\)) in any cell adjacent to the outer boundary. The plume reaches the outer boundary within the 200-day injection period in 96\% of the 20,000 realizations, resulting in retained trajectory lengths \(L_j\) ranging from 92 to 200 samples, with a median of 145. All retained trajectories are longer than the burst length \(n_{\mathrm{data}}=60\). With a sampling fraction of 80\%, we obtain approximately \(1.4\times10^6\) training bursts from the 19,900 training trajectories.

Before training, the plume-center coordinates, which are strictly positive, are transformed as $\ell=\ln Q$ componentwise. Each transformed coordinate is then standardized and min-max scaled to $[0,1]$ separately, following the procedure described in Section~\ref{sec:results-1P}. We employ the same neural network architecture as in the single-phase cases. For each test realization, the first 40 days of plume-center observations are supplied as the initial history. Since the QoI has two components, we evaluate the relative $L^2$ errors of $x_c$ and $z_c$ individually, as well as the  joint error of $Q^n=(x_c(t^n),z_c(t^n))^\top$, using ~\eqref{eq:relative_l2_error}.

\begin{figure}[htbp]
    \centering
    \includegraphics[width=0.48\textwidth]{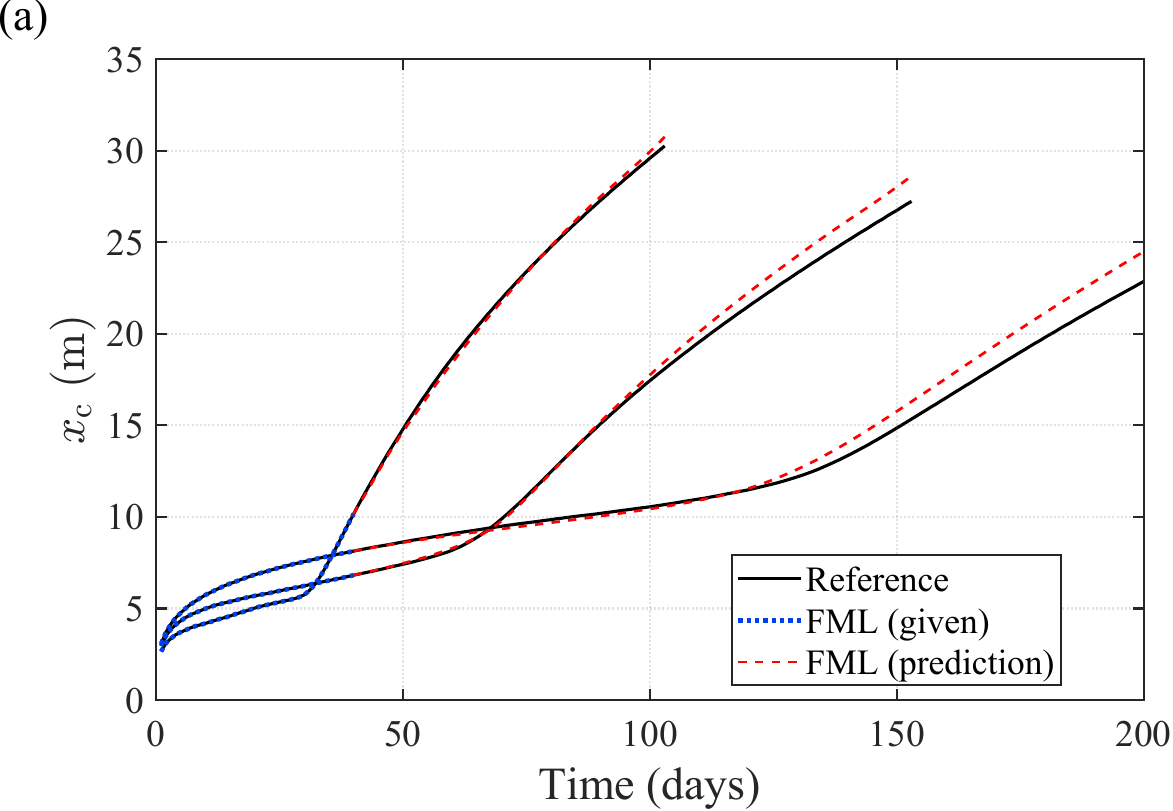}
    \includegraphics[width=0.48\textwidth]{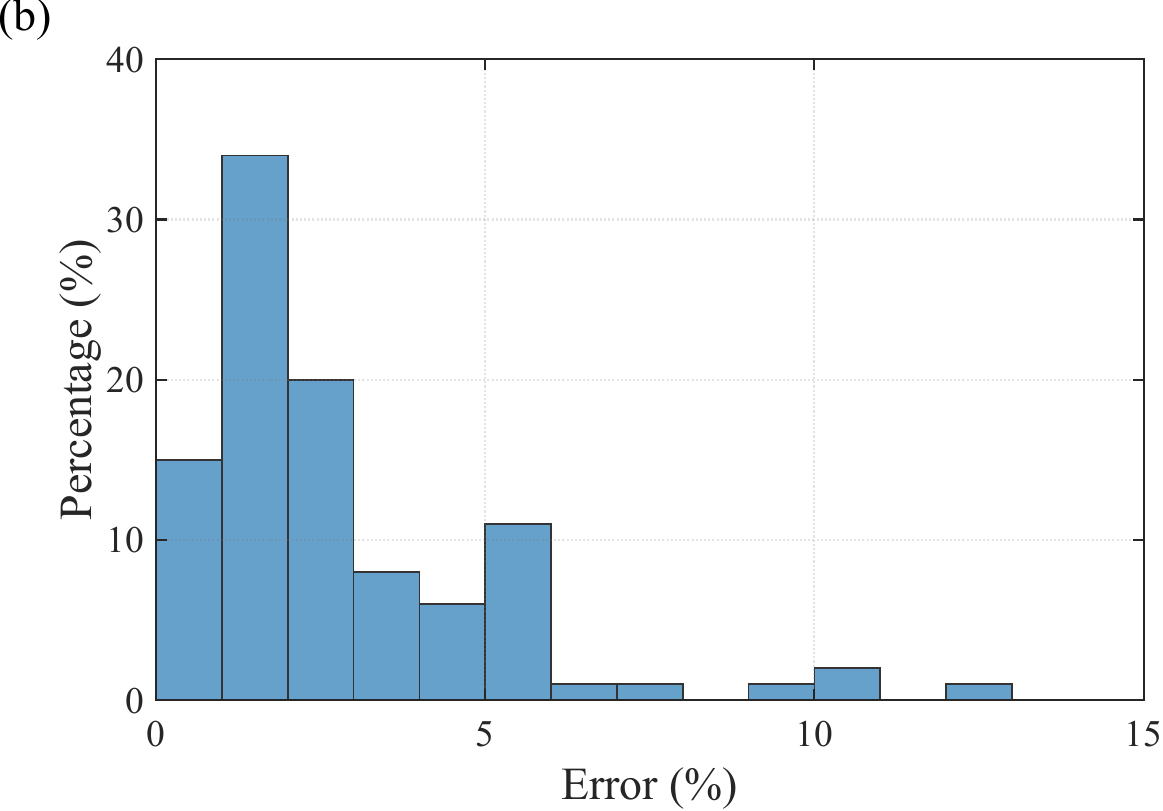}
     \includegraphics[width=0.48\textwidth]{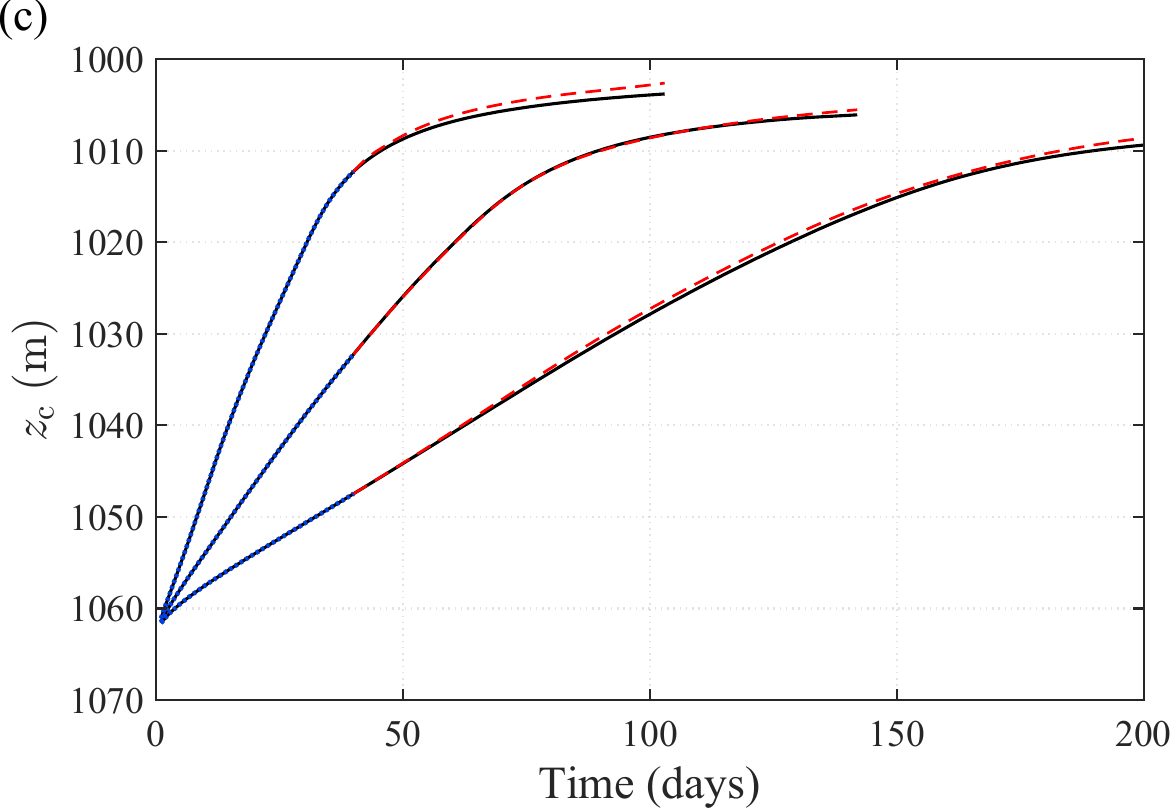}
    \includegraphics[width=0.48\textwidth]{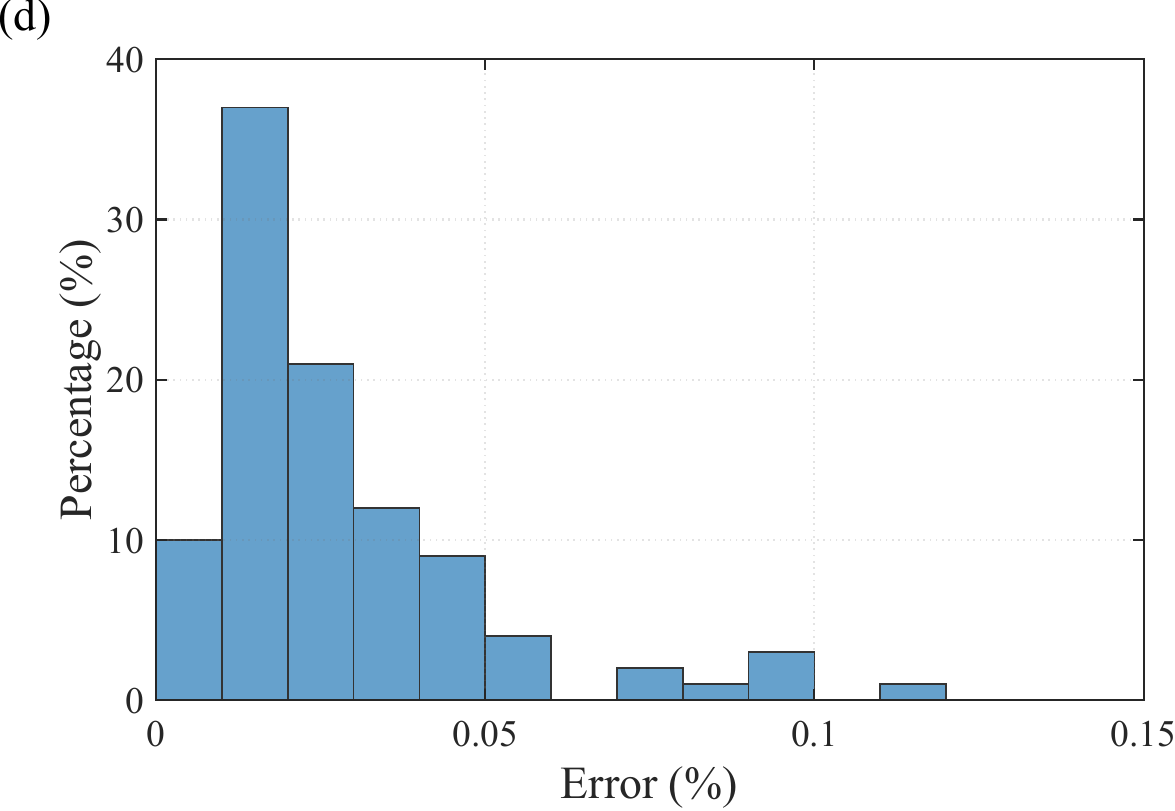}
    \caption{Radial position \(x_c\) (top) and depth \(z_c\) (bottom) of the CO$_2$ plume center under constant-rate injection (CI2P). (a, c) MRST Reference trajectories (solid black lines) and FML predictions (dashed red lines) for three representative test realizations. The initial histories are shown in blue. (b, d) Distributions of relative \(L^2\) errors over 100 test realizations.}
    \label{fig:CI2P}
\end{figure}

Figure~\ref{fig:CI2P} compares the FML predictions  of the radial position $x_c$ and depth $z_c$ of the CO$_2$ plume center with the reference solutions for three representative test realizations. After an initial period of rapid radial spreading around the injection well, the plume migrates predominantly upward due to buoyancy, with relatively slow radial movement. As CO$_2$ accumulates beneath the top of the formation, upward migration slows and radial spreading accelerates. The timing of this transition varies substantially across permeability realizations, ranging from approximately 30 days to more than 130 days in the three examples. Interestingly, for two of the three realizations, this transition occurs beyond the initial 40-day observation period, in one case nearly 100 days later. The FML surrogate successfully captures the timing of this transition and the subsequent evolution of both coordinates, with slight overpredictions of the migration distances at later times.  The median relative $L^2$ error in $x_c$ is $2.1\%$, with 83\% of the test realizations having errors below $5\%$ (Figure~\ref{fig:CI2P}(b)). The relative \(L^2\) errors in \(z_c\) are below 0.12\% for all test realizations (Figure~\ref{fig:CI2P}(d)). We note that the small relative errors in \(z_c\) are partly due to the normalization in Equation~\eqref{eq:relative_l2_error}, since the absolute depth is approximately 1000 m, whereas the vertical migration distance is less than 60 m.

\begin{figure}[htbp]
    \centering
    \includegraphics[width=0.48\textwidth]{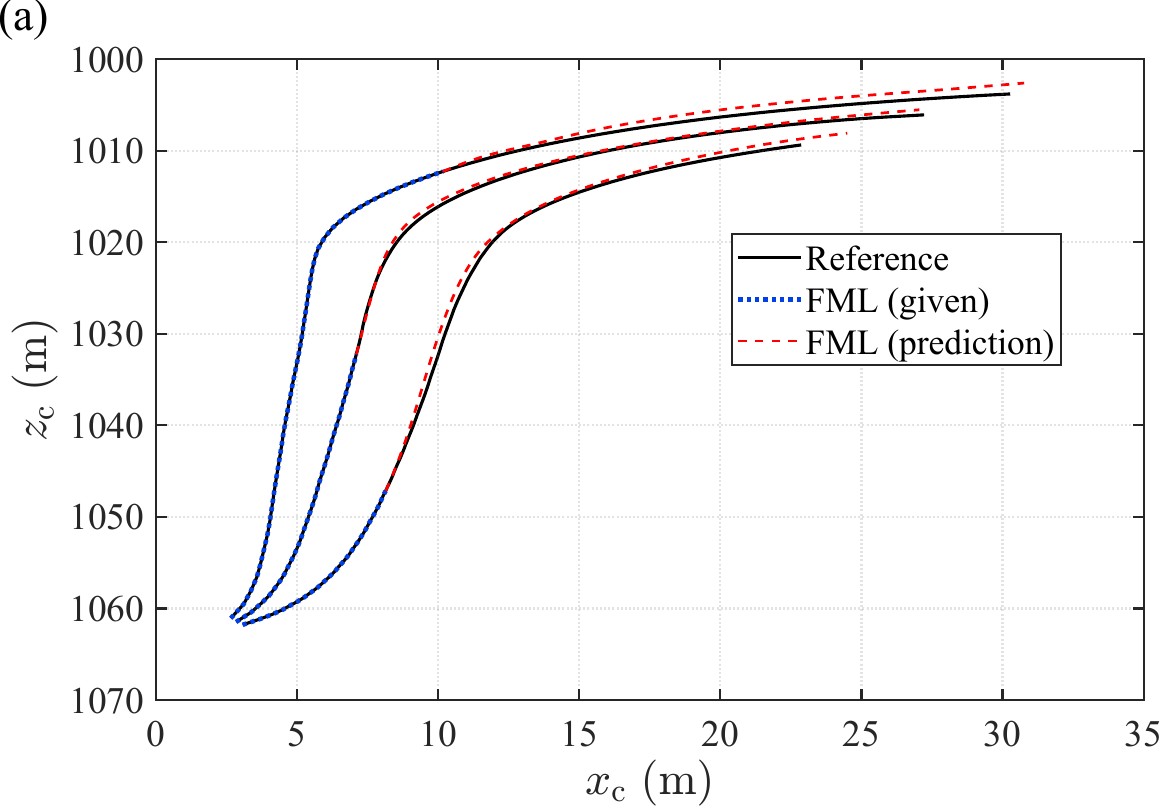}
    \includegraphics[width=0.48\textwidth]{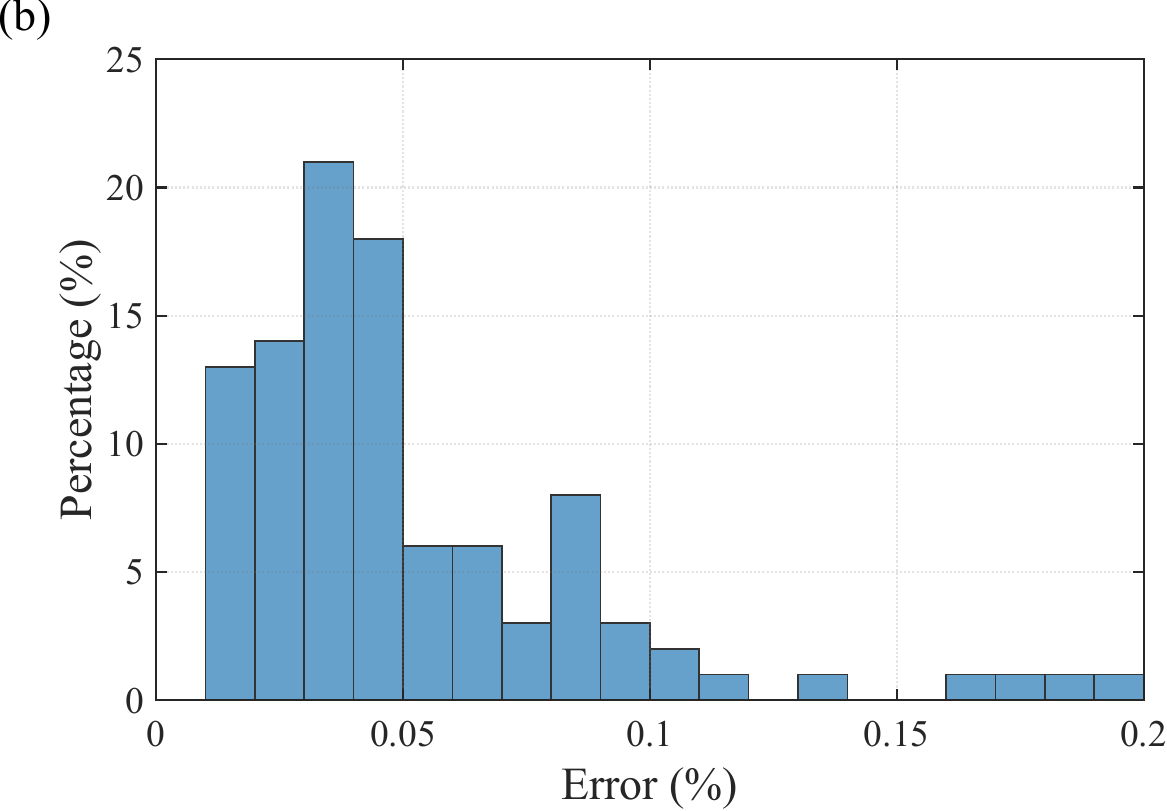}
    \caption{CO$_2$ plume-center trajectories in the $x$--$z$ plane under constant-rate injection (CI2P). (a) MRST Reference trajectories (solid black lines) and FML predictions (dashed red lines) for three representative test realizations. The initial histories are shown in blue. (b) Distribution of joint relative $L^2$ errors of the two coordinates over the 100 test realizations.}
    \label{fig:CI2P_xz}
\end{figure}

Figure~\ref{fig:CI2P_xz}(a) combines the two predicted coordinates to illustrate the plume-center trajectories in the \(x\)–\(z\) plane. The FML surrogate captures the transition from predominantly upward migration driven by buoyancy to predominantly radial spreading beneath the top of the formation, as well as the variability in the migration paths across permeability realizations. The joint relative \(L^2\) errors are below 0.2\% for all test realizations (Figure~\ref{fig:CI2P_xz}(b)). Since the normalization is dominated by the absolute depth, the coordinate-wise errors provide a more informative assessment of the prediction accuracy. These results demonstrate that the effects of permeability heterogeneity on plume migration can be captured directly from the observed plume-center histories, without explicitly characterizing the permeability field or reconstructing the pressure and saturation fields.

\subsection{Coupled flow-geomechanical fault response}\label{sec:results-fault}
For the coupled flow–geomechanical problem described in Section~\ref{sec:setup-fault}, we discretize the domain into 19,360 quadrilateral cells, with cell sizes decreasing from approximately 25 m in the far field to 2.5 m near the fault. The fault zone is resolved by a single column of 800 cells. We employ the fully coupled poroelastic \texttt{black-oil} model in MRST, which combines a finite-volume discretization of the flow equations with a virtual element discretization of the geomechanical equations. Each realization is simulated for $T = 240$ hours with a uniform time step of \(\Delta t=48\) min, giving 300 reporting times. At each reporting time, the maximum slip tendency \(T_{\max}\) is computed from the simulated stress and pressure fields as described in Section~\ref{sec:setup-fault}.

We consider 2,000 values of the fault permeability \(k_f\) distributed approximately uniformly in \(\log_{10}k_f\) over the range \([10^{-18},10^{-16}]\,\mathrm{m}^2\). Each permeability value is simulated at the five injection rates specified in Section~\ref{sec:setup-fault}, yielding 10,000 trajectories. For each trajectory, we discard all samples starting from the first reporting time at which \(T_{\max}\) exceeds the threshold \(T_{\mathrm{crit}}=1\). The threshold is exceeded in 3,444 trajectories (34\%), all at the two highest injection rates and none before \(t=204\,\mathrm{h}\), so that the retained trajectory lengths range from 254 to 300 samples. We reserve 100 trajectories for testing and obtain approximately \(1.8\times10^6\) training bursts from the remaining 9,900 trajectories.

Before training, the maximum slip tendency, which is strictly positive, is transformed as $\ell=\ln Q$, and the injection rate is transformed using a signed logarithm. Both are then standardized and min-max scaled to $[0,1]$, using statistics computed from the training datasets, following the procedure described in Section~\ref{sec:results-1P}. The FML surrogate employs the same neural network architecture as in Sections~\ref{sec:results-1P} and~\ref{sec:results-2P}.

\begin{figure}[!htbp]
    \centering
    \includegraphics[width=0.48\textwidth]{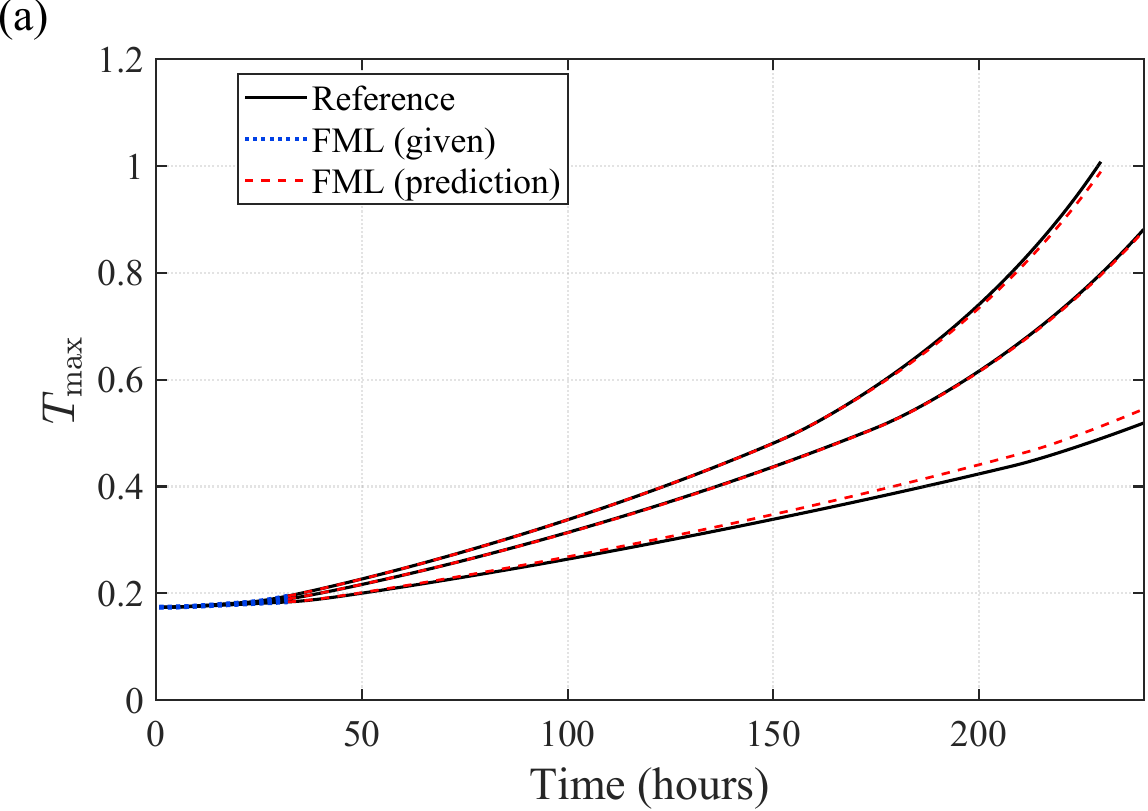}
    \includegraphics[width=0.48\textwidth]{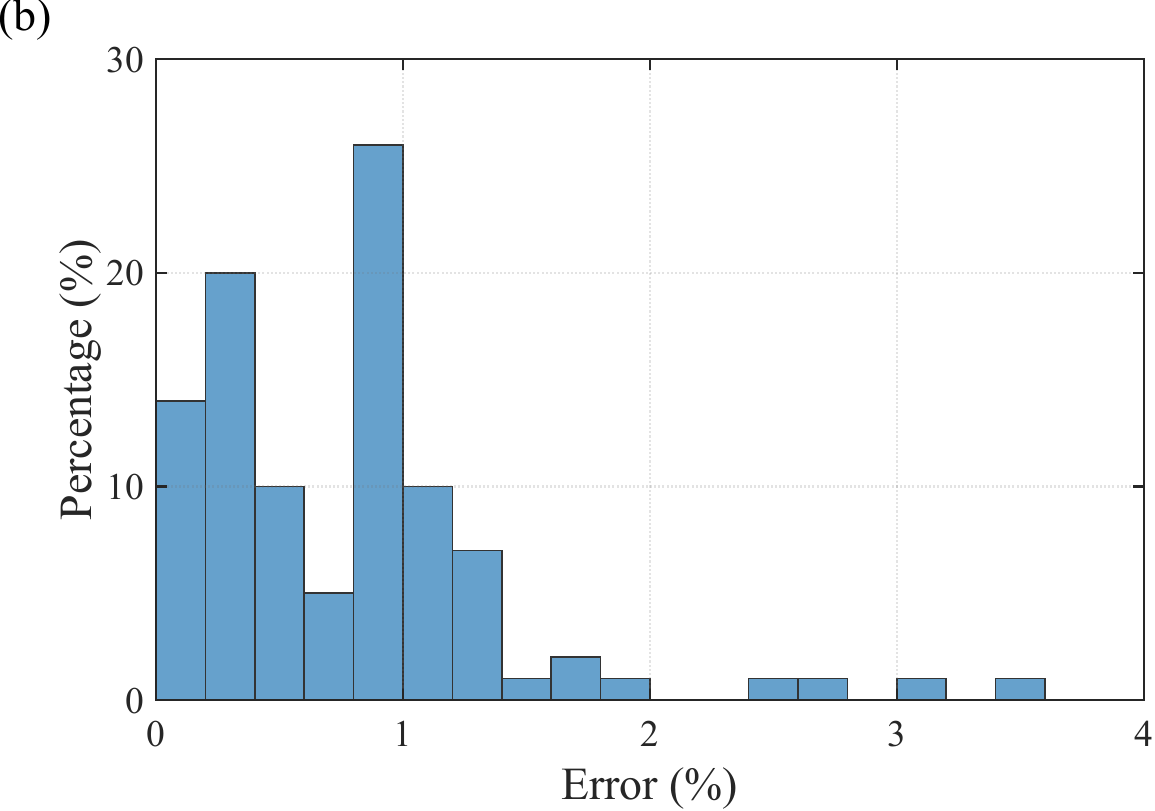}
    \caption{Maximum fault slip tendency $T_{\max}$ under constant-rate CO$_2$ injection (CR2D). (a) MRST reference trajectories (solid black lines) and recursive FML predictions (dashed red lines) for three representative test trajectories, with injection rates of $0.016$, $0.020$, and $0.024\,\mathrm{kg/s}$ from bottom to top.  The initial histories are shown in blue. (b) Distribution of relative $L^2$ errors,  over the 100 test trajectories.}
    \label{fig:CR2D_pred_error}
\end{figure}

Figure~\ref{fig:CR2D_pred_error}(a) compares the FML predictions of the maximum slip tendency with the reference solutions for three representative test trajectories. All three trajectories start from the same initial value of  $T_{\max}\approx0.17$ and remain nearly indistinguishable during the first $32\,\mathrm{h}$ of injection.
 The responses subsequently diverge, with increasingly rapid growth in slip tendency toward the end of the injection period.  The FML surrogate accurately captures this divergence and the subsequent acceleration, with a slight overprediction at later times for the lowest injection rate. The median relative $L^2$  error is $0.8\%$, with 92\% of the test trajectories having errors below $1.4\%$ (Figure~\ref{fig:CR2D_pred_error}(b)).

Interestingly, substantial variability in slip tendency is also observed under the same injection rate. For example, among the test trajectories with $q_{\mathrm{inj}}=0.020\,\mathrm{kg/s}$, the values of $T_{\max}$ differ by less than $0.002$ at the end of the initial observation period but range from $0.72$ to $0.94$ at $240$ h. These results suggest that even small differences in the early slip tendency  histories can provide sufficient information to predict the subsequent hydromechanical response without explicitly characterizing the fault permeability.

\subsection{Discussions}\label{sec:diss}
Table~\ref{tab:computational-cost} compares the computational costs of the full-order simulations and FML predictions for the 100 test trajectories in each case. All timing measurements were performed on the same workstation equipped with an Intel Xeon w9-3595X CPU and 502 GiB of RAM. The full-order simulations were performed using MRST 2024b in MATLAB R2025b, with each simulation running in a single-threaded MATLAB process. The FML surrogates were implemented in PyTorch 2.5.1 and trained on a single NVIDIA RTX 5000 Ada Generation GPU. All FML predictions were performed on the CPU.

\begin{table}[!htbp]
    \centering
\caption{Full-order state and QoI dimensions, average computational times per trajectory for MRST simulations and FML predictions, and corresponding amortized speedups over 100 test trajectories for each case.}
    \label{tab:computational-cost}
    \small
    \setlength{\tabcolsep}{9pt}
    \begin{tabular}{lccccc}
        \hline
        & $N_S$ & $N_Q$ & avg $t_{\mathrm{MRST}}$ (s)
             & avg $t_{\mathrm{FML}}$ (s)
             & avg Speedup \\
        \hline
        CI1P & 1{,}024 & 1 & 2.7       & $6.2\times10^{-3}$  & $4.3\times10^{2}$ \\
        PI1P & 1{,}024 & 1 & 3.1       & $1.45\times10^{-2}$ & $2.1\times10^{2}$ \\
        CI2P & 8{,}192 & 2 & 42.5      & $1.8\times10^{-3}$  & $2.4\times10^{4}$ \\
        CR2D & 79{,}382 & 1 & 1{,}715.0 & $2.4\times10^{-4}$ & $7.1\times10^{6}$ \\
        \hline
    \end{tabular}
\end{table}

Across the four cases, the dimension of the full-order state ranges from \(O(10^3)\) to \(O(10^5)\), while the dimension of the QoI remains at most two. The average computational time per full-order simulation increases from approximately 3 seconds for single-phase flow to 43 seconds for two-phase flow and 29 min for the coupled flow–geomechanical problem. The corresponding FML predictions require only 0.24–14.5 milliseconds per trajectory. Since the FML surrogates directly advance the QoIs in time, their computational costs depend primarily on the network architecture, the dimensions of the input histories, and the number of recursive prediction steps, with no explicit dependence on \(N_S\). Consequently, the computational advantage of FML becomes particularly pronounced for high-dimensional problems involving coupled physical processes. The amortized speedups range from \(O(10^2)\) for single-phase well production to \(O(10^4)\) for two-phase CO$_2$ plume migration and \(O(10^6)\)–\(O(10^7)\) for the coupled flow–geomechanical fault response.

Beyond computational efficiency, an important implication of our results is that observations of subsurface QoIs may provide sufficient information for predicting their subsequent evolution, even when these observations are insufficient to uniquely characterize the underlying geological properties. For example, in the case of CO$_2$ plume migration, the first 40 days of plume-center observations allow the FML surrogate to capture the transition from predominantly upward migration to radial spreading occurring nearly 100 days beyond the observation period. This capability is particularly appealing for subsurface applications, where geological characterization through history matching often involves solving computationally expensive and ill-posed inverse problems. When the ultimate objective is to predict a few QoIs of engineering interest, the proposed approach offers an alternative workflow in which newly acquired observations can be directly incorporated into the prediction without repeatedly estimating the geological properties or reconstructing the full physical state.

While the present study considers a limited number of operating schedules, extending the proposed framework to accommodate more general time-dependent controls is feasible. In our previous work on learning nonautonomous dynamical systems~\citep{lu2024data,ly2026data}, we demonstrated that a local parameterization of time-dependent inputs enables surrogate models to predict system responses under previously unseen control inputs. Following a similar approach, we can incorporate locally parameterized injection schedules into the memory-based FML framework and train the surrogate over a range of operating conditions. Combined with the computational savings demonstrated in Table~\ref{tab:computational-cost}, this extension would enable efficient evaluation of alternative operating strategies for control and optimization under geological uncertainty. For example, in geological CO$_2$ storage, one could optimize injection schedules to maximize the amount of CO$_2$ stored subject to constraints on plume migration and fault stability. The ability to continuously update such predictions and operating strategies as new monitoring data become available makes the proposed framework particularly attractive for developing subsurface digital twins. Assessing its robustness to sparse, irregularly sampled, and noisy observations remains an important direction for future work.

\section{Conclusions}\label{sec:conclusions}

In this work, we developed memory-based Flow Map Learning (FML) framework for directly predicting subsurface quantities of interest (QoIs) under hidden geological uncertainty. By treating time-independent geological properties as unresolved variables in an augmented dynamical system, we account for their influence on the QoI dynamics through memory.  The resulting surrogate models require only finite histories of the QoI and available operational controls as inputs, without  explicit knowledge of the underlying geological properties during either training or prediction.

We demonstrated the predictive capability of the proposed framework for single-phase well production, two-phase CO$_2$ plume migration, and coupled flow–geomechanical fault response. Across these problems, the learned models accurately reproduced distinct transient responses associated with geological variability over prediction horizons substantially longer than the initial observation periods. Despite the increasing complexity and dimensionality of the underlying physical models, the computational cost of predicting the QoIs remained on the order of milliseconds per trajectory.

An important question that remains open is how much information about the unresolved physical states and geological properties can be inferred from a finite history of the QoIs. While this study focuses on learning the evolution of QoIs from their own histories, additional observables may provide complementary information and further improve predictive accuracy. This is particularly relevant given the growing availability of subsurface monitoring data and advances in sensing and geophysical imaging techniques. For example, in reservoir production, pressure measurements at monitoring wells may reveal differences in hydraulic connectivity that are difficult to distinguish from production-rate histories alone. Similarly, in geological CO$_2$ storage, observations of the vertical extent of the plume may help anticipate the onset of lateral spreading beneath the caprock. Identifying which observables are most informative for predicting a given QoI and characterizing their temporal relationships with the QoI are important directions for future work. Together with an understanding of the memory length required for accurate prediction, these investigations could help us make more effective use of existing monitoring data and inform the design of future monitoring strategies, including the selection of measurement types, locations, and sampling frequencies.

%\section*{Acknowledgments}
%This work was supported in part by Department of Energy under award DE-SC0023171, the Air Force Office of Scientific Research under award FA9550-26-1-0002 and the National Science Foundation under award 2615649.

\section*{Data availability}
The data and code underlying this study will be made publicly available in a GitHub repository (\url{https://github.com/XZhang-2021/Learning-to-Predict-Subsurface-Quantities-of-Interest-from-Their-Own-Histories})
%\hltd{tbd} upon publication.

\appendix
\section{Permeability Ensembles}\label{perm}
\begin{table}[!htbp]
\centering
\caption{Generation parameters and statistical characteristics of the heterogeneous permeability ensembles. }
\label{tab:perm-ensemble}
\small
\begin{tabular}{lcc}
\hline
 & \makecell{(CI1P, PI1P)} & \makecell{(CI2P)} \\
\hline
Number of realizations & $20{,}000$ & $20{,}000$ \\
Correlation lengths $a_1$, $a_2$ (m) & $391$--$781$ & $25$--$50$ \\
Permeability range (mD) & $[0,200]$ & $[0,200]$ \\
Ensemble mean (mD) & $42.9$ & $44.3$ \\
Ensemble standard deviation (mD) & $16.2$ & $14.9$ \\
Range of realization means (mD) & $[1.9,174.7]$ & $[6.5,130.3]$ \\
Range of realization standard deviations (mD) & $[0.5,10.2]$ & $[1.5,21.7]$ \\
\hline
\end{tabular}
\end{table}
The heterogeneous permeability fields used in (CI1P), (PI1P), and (CI2P) are generated by filtering uniformly distributed white noise in the Fourier domain with the amplitude spectrum of an exponential autocorrelation function, corresponding to the von Kármán correlation model with Hurst exponent \(1/2\)~\citep{carpentier2009conservation}. The corresponding power spectrum is proportional to
\[
(1+a_1^2\kappa_1^2+a_2^2\kappa_2^2)^{-3/2},
\]
where \((\kappa_1,\kappa_2)\) are the wavenumbers and \((a_1,a_2)\) are the correlation lengths in the two grid directions. For each realization, \(a_1\) and \(a_2\) are independently sampled from a discrete uniform distribution over 25–50 grid cells. The filtered fields are normalized to \(w\in[0,1]\) using the extrema of the entire ensemble and mapped to permeability by
\[
k=200\frac{e^{e^w}-e}{e^e-e}\ \mathrm{mD}.
\]

\section{Model parameters}\label{app:params}
\begin{table}[!htbp]
\centering
\caption{Physical parameters and operating conditions of the single-phase quarter five-spot model ((CI1P) and (PI1P)). The water density depends on pressure as $\rho_w=\rho_{w,\mathrm{ref}}\exp\left[c_w(P_w-P_{\mathrm{ref}})\right]$.}
\label{tab:params-1p}
\small
\begin{tabularx}{\textwidth}{@{}ll>{\raggedright\arraybackslash}X@{}}
\hline
Parameter  & Value \\
\hline
Porosity  $\phi$ & $0.2$\\
Reference water density $\rho_{w,\mathrm{ref}}$ & $1014\,\mathrm{kg/m^3}$ at $P_{\mathrm{ref}}=0\,\mathrm{Pa}$ \\
Water compressibility $c_w$ & $10^{-5}\,\mathrm{bar^{-1}}$ \\
Water viscosity $\mu_w$ & $1\,\mathrm{cP}$ \\
Wellbore radius & $0.1$m for both wells\\
(PI1P) injection schedule&
 $
        \begin{cases}
            p_{\mathrm{bh,inj}}(t)=108\,\mathrm{bar},
            & 0\leq\theta(t)<4\,\mathrm{day},\\
            p_{\mathrm{bh,inj}}(t)=118\,\mathrm{bar},
            & 4\,\mathrm{day}\leq\theta(t)<8\,\mathrm{day},\\
            q_{\mathrm{inj}}(t)=320\,\mathrm{m^3/day},
            & 8\,\mathrm{day}\leq\theta(t)<10\,\mathrm{day}.\\
        \end{cases}
$\\
&        $\theta(t)=t\bmod(10\,\mathrm{days})$\\
&denotes the elapsed time within each injection cycle.\\
\hline
\end{tabularx}
\end{table}

\begin{table}[!htbp]
\centering
\caption{Physical parameters of the two-phase CO$_2$ plume-migration model (CI2P).}
\label{tab:params-2p}
\small
\begin{tabularx}{\textwidth}{@{}l>{\raggedright\arraybackslash}X@{}}
\hline
Parameter & Value \\
\hline
Porosity $\phi$ & $0.2$ \\
Rock compressibility & $1.45\times10^{-10}\,\mathrm{Pa^{-1}}$ \\
Temperature&	\(80^\circ\mathrm{C}\)\\
Surface densities & $1068.9\,\mathrm{kg/m^3}$ (brine) and $1.8683\,\mathrm{kg/m^3}$ (CO$_2$) \\
Relative permeability & Reservoir curves in Figure~\ref{fig:relperm}(a) \\
Gravitational acceleration $|\boldsymbol g|$ & $9.80665\,\mathrm{m/s^2}$ \\
Wellbore radius& $0.1$m\\
\hline
\end{tabularx}
\end{table}

\begin{table}[!htbp]
\centering
\caption{Physical parameters of the coupled flow-geomechanical fault model (CR2D). The CO$_2$–brine fluid properties, pore compressibility, and gravitational acceleration are the same as those in Table~\ref{tab:params-2p}. The relative permeability and capillary pressure curves of the three saturation regions are shown in Figure~\ref{fig:relperm}.}
\label{tab:params-fault}
\small
\begin{tabularx}{\textwidth}{@{}l>{\raggedright\arraybackslash}X@{}}
\hline
Parameter & Value \\
\hline
Fault zone width & $2.5\,\mathrm{m}$\\
Caprock thickness & $150$m for each layer\\
Porosity $\phi$ & $0.1$ (reservoir, aquifers, and fault); $0.01$ (caprock) \\
Permeability & $10^{-13}\,\mathrm{m^2}$ (reservoir); $10^{-14}\,\mathrm{m^2}$ (upper aquifer); $10^{-15}\,\mathrm{m^2}$ (basal aquifer); $10^{-20}\,\mathrm{m^2}$ (caprock) \\
Brine relative permeability $k_{rb}$ & Equal to $1$ for $S_g$ below $0.3092$ (reservoir and aquifers), $0.43$ (caprock), and $0.3696$ (fault), then decreasing to $0$ at $S_g=1$ (Figure~\ref{fig:relperm}(a)) \\
End-point $k_{rg}$ & $0.7$ (reservoir and aquifers); $0.4$ (caprock); $0.55$ (fault) \\
Capillary pressure $P_{\mathrm{cap}}$ & $0$ (reservoir and aquifers); $0.16$--$1.36\,\mathrm{MPa}$ (caprock); $0.08$--$0.68\,\mathrm{MPa}$ (fault) \\
Young's modulus $E$ & $10\,\mathrm{GPa}$ (reservoir, aquifers, and caprock); $5\,\mathrm{GPa}$ (fault)\\
Poisson's ratio $\nu$ & $0.25$ \\
Biot coefficient $\alpha_{\mathrm B}$ & $1$ \\
Bulk density $\rho_{\mathrm{bulk}}$ & $2260\,\mathrm{kg/m^3}$ \\
Ratio of horizontal to vertical stress & $0.7$ \\
Hydraulic boundary conditions & Hydrostatic pressure (top, bottom, and right); no flow (left) \\
Mechanical boundary conditions & Rollers (left and bottom); overburden stress $\sigma_v$ (top); $\sigma_h=0.7\,\sigma_v$ (right) \\
Injection depth & $1512.5$m\\
Wellbore radius & $0.2$m\\
\hline
\end{tabularx}
\end{table}
\begin{figure}[!htbp]
  \centering
  \includegraphics[width=\textwidth]{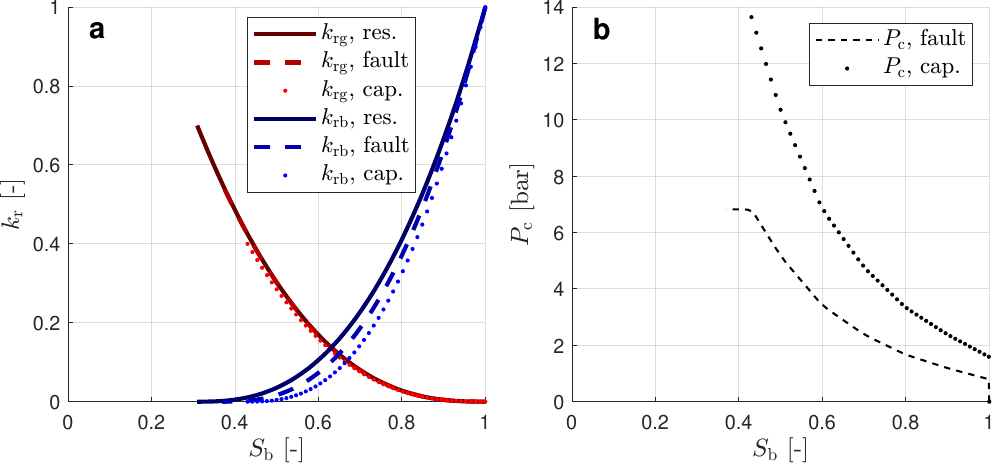}
  \caption{ Relative permeability of gas and brine phases in the injection reservoir/aquifer, fault, and caprock of (CR2D) and capillary
pressure curves for the fault and caprock. The capillary pressure was set to 0 in the injection reservoir. For (CI2P), the same relative permeability curve in reservoir region is employed.}
  \label{fig:relperm}
\end{figure}

\clearpage

\bibliography{main}

\end{document}